\pdfoutput=1
\documentclass[11pt]{article}

\usepackage[T1]{fontenc}
\usepackage[utf8]{inputenc}
\usepackage{lmodern}
\usepackage[margin=2.5cm]{geometry}
\usepackage{setspace}
\usepackage[super,sort&compress,comma]{natbib}
\usepackage{graphicx}
\usepackage{booktabs}
\usepackage{amsmath}
\usepackage{xcolor}
\usepackage[hidelinks]{hyperref}
\usepackage{float}

\graphicspath{{figures/}}

\title{LLM Tool Use over MCP: Tool-Level Experience and Cross-Server Interoperability
in Engineering Design}
\author{Amir Behbahanian\thanks{Independent researcher. Corresponding author. Email: \texttt{amir.behbahanian@gmail.com}} \and
Kyungjin Moon\thanks{Independent researcher. Email: \texttt{Jimin96@gmail.com}}}
\date{}

\begin{document}

\maketitle

\begin{abstract}
Language-model agents can now drive engineering software, but they often stop short of a finished
design, repeat failed steps or need a person to close the loop. We built Pallas14, an environment in
which an agent drives five engineering programs (KiCad, ngspice, FreeCAD, Elmer and openEMS) through
the Model Context Protocol, and tested two ideas. The first is experience kept with each tool: rules
and write-ups that the agent records after each run and reads before the next. After the agent built
15 training boards, it built 15 unseen boards twice each, with and without this experience. With
experience, 16 of 30 runs passed every required check, against 8 of 30 without (paired two-sided
exact Wilcoxon test, $p = 0.035$). Experience removed most design rule violations, but not the
unconnected pads that the agent's own check could not see. The second idea is passing design files
directly between the programs. One request took a regulator board through all five programs with no
person between the steps; 12 of 16 tasks passed once four defects in the environment were fixed. Experience helps where the tool reports the
problem, and automated chains carry numerical errors as faithfully as files.

\end{abstract}

\section*{Introduction}

Large language models (LLMs) no longer only answer questions. They now act through external
tools. Early systems taught a model to call a search engine, a calculator or a translator from
inside its own text\cite{schick2023toolformer}. Others routed each request to an expert
module\cite{karpas2022mrkl} or let the model browse the web as it wrote\cite{nakano2021webgpt}.
ReAct then interleaved reasoning with action\cite{yao2023react}. The model plans a step, calls a
tool, reads the result and revises its plan. This loop is now the common pattern of LLM agents.
Later work lets the model write a program and hand it to an interpreter\cite{gao2023pal,wang2024codeact},
or choose among thousands of models and application programming interfaces (APIs)
\cite{shen2023hugginggpt,qin2024toolllm,patil2024gorilla}. Surveys of the field see tool use as
the main way to give a model what it lacks on its own, such as exact arithmetic, current facts
and the ability to act\cite{mialon2023augmented,qin2024toollearning}.

Until recently, each pair of model and tool needed its own interface. The Model Context Protocol
(MCP), released by Anthropic in late 2024, removes this cost\cite{anthropic2024mcp}. A tool is
wrapped once as an MCP server. The server lists its functions and their arguments, and any MCP
client can find and call them. The protocol spread quickly, and its design and security risks
have been surveyed\cite{hou2025mcp}. New benchmarks run agents against live MCP servers on
realistic, multi-step tasks\cite{luo2025mcpuniverse,wang2026mcpbench}. At the same time,
scientific and engineering software has been handed to LLM agents. ChemCrow gives a model
eighteen chemistry tools\cite{bran2024chemcrow}. Coscientist plans and runs chemical experiments
on laboratory hardware\cite{boiko2023coscientist}. Software agents edit and test real code bases
through purpose-built interfaces\cite{jimenez2024swebench,yang2024sweagent}. In hardware design,
agents drive a chip design flow through generated scripts\cite{wu2024chateda}, design a processor
through conversation\cite{blocklove2023chipchat}, and design analog circuits checked by a circuit
simulator\cite{lai2025analogcoder}. For printed circuit boards, new benchmarks test whether models
can reason about placement and routing\cite{li2026pcbbench} and whether agents can route real boards
when KiCad's own engine judges the result\cite{song2026pcbworld}. In mechanics, agent teams write and run finite element codes
for elasticity problems\cite{ni2024mechagents}.

These studies also show where tool-using agents fail. In AgentBench, many failed tasks end when
the agent runs out of turns, often after it has repeated the same output many
times\cite{liu2024agentbench}. Software agents fall into chains of repeated edits that tend to
continue once started\cite{yang2024sweagent}. A study of multi-agent systems names step repetition
and weak checking of results among the main causes of failure\cite{cemri2025mast}. Without an
outside signal, a model often cannot correct its own mistakes\cite{huang2024selfcorrect}. On live
MCP servers, the best models finish fewer than half of the tasks. Long chains of calls, large
tool sets and dependencies between calls are the main obstacles\cite{luo2025mcpuniverse,wang2026mcpbench}.
In engineering design, the build cycle is often left open or closed by a person. The Chip-Chat
processor was designed with an engineer steering the model\cite{blocklove2023chipchat}. The chip
design, analog and mechanics agents each work inside one tool or one fixed
flow\cite{wu2024chateda,lai2025analogcoder,ni2024mechagents}. A real product, however, passes
through several programs. A circuit is drawn and simulated, laid out on a board, fitted into an
enclosure, and checked for heat and for electromagnetic behaviour. Each program has its own file
formats, conventions and failure modes. Each hand-off between programs is one more place where an
agent can stop, loop, or ask a person what to do.

This paper makes two contributions toward an agent that carries a design through such a chain on
its own. The first is \emph{MCP experience}, a memory kept with each MCP server. Each server has an
experience repository with a ledger of past runs, a file of rules learned from them, and a short
write-up of each run. The agent reads the repository before its first call to the tool. When
asked, it records what the run taught it. Earlier work keeps experience with the agent or the
task, as reflections\cite{shinn2023reflexion}, insights\cite{zhao2024expel}, reusable
workflows\cite{wang2025awm} or a library of skills\cite{wang2024voyager}. Keeping it with the tool
means that a lesson about a program, such as a design rule it enforces or a call sequence that
fails, reaches every later run that uses that program. We hypothesise that an agent with this
experience completes more designs in full than the same agent without it, with fewer circular
repairs and fewer requests for human help. The second contribution is \emph{cross-MCP transfer}.
The servers pass the files of a design directly to each other. A schematic drawn in KiCad is
simulated in ngspice. The board is fitted into an enclosure in FreeCAD. Its heat and
electromagnetic behaviour are analysed in Elmer and openEMS. No person moves files or converts
formats between the steps. Both ideas are built into Pallas14, an integrated development
environment that runs these five programs as MCP servers for an LLM agent. We built Pallas14 to
support research on such agents and to help close the gap in designs that span several fields of
engineering, where electrical, mechanical, thermal and electromagnetic work must fit together. It is
open source, under the MIT licence, and free to download and use.

The Results section reports two experiments. In the first, an agent builds fifteen boards to fill
the experience repository. It then builds fifteen boards it has not seen, twice each, with and
without that experience. The second experiment tests each server alone and the useful groups of
servers together. The Discussion relates the results to the failures described above. The
Methods section describes the environment, the experience repository, the hand-offs between
servers and the design of both experiments.

\section*{Results}

Both experiments ran on one laptop, with one model (Claude Opus 5.5) acting through the installed
Pallas14 application. Each run received a single written request and could not ask questions.
A checker outside the agent scored every run against tests fixed before the first run (Methods).

\subsection*{The agent wrote its own experience library}

\begin{figure}[tbp]
  \centering
  \includegraphics[width=\linewidth]{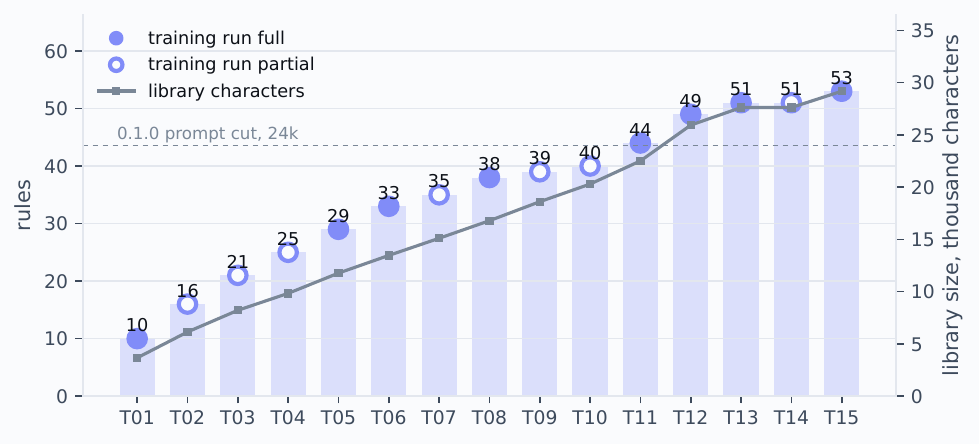}
  \caption{\textbf{The experience library grown during training.} Bars give the number of rules
  in the KiCad rules file after each training run; the grey line gives its size in characters.
  Filled markers are runs that passed every mandatory check. The dashed line marks the prompt
  limit of the build used in training (Methods).}
  \label{fig:library}
\end{figure}

In the training phase of experiment 1, the agent built fifteen printed circuit boards in KiCad,
one after another, from an empty experience repository. After each board it was asked to record
what it had learned. Fourteen of the fifteen runs did so; the fourteenth run (T14) hit the 90-minute limit
before it could write. The rules file grew from 10 rules after the first board to 53 rules after
the last (Fig.~\ref{fig:library}). The frozen library holds 53 rules in 28,646 characters, plus a
ledger of the runs and 14 write-ups. Eight of the fifteen training boards passed every mandatory
check. The library was then frozen and was not changed again.

\subsection*{Experience doubled the number of complete boards}

Fifteen new boards, not seen in training, were each built four times: twice with the frozen
library and twice with an empty repository. A board counts as \emph{full} when it passes every
mandatory check, from the electrical rule check to the manufacturing files. With experience, 16
of 30 runs were full (53\%). Without it, 8 of 30 were full (27\%). The result held in both passes:
8 of 15 with experience in each pass, against 3 and then 5 of 15 without
(Table~\ref{tab:exp1}). The plan fixed one pass. We added the second pass after the first had been
analysed, because the first pass alone was too small to be conclusive; the test used to combine the
two passes was fixed before the second pass ran (Methods).

\begin{figure}[tbp]
  \centering
  \includegraphics[width=\linewidth]{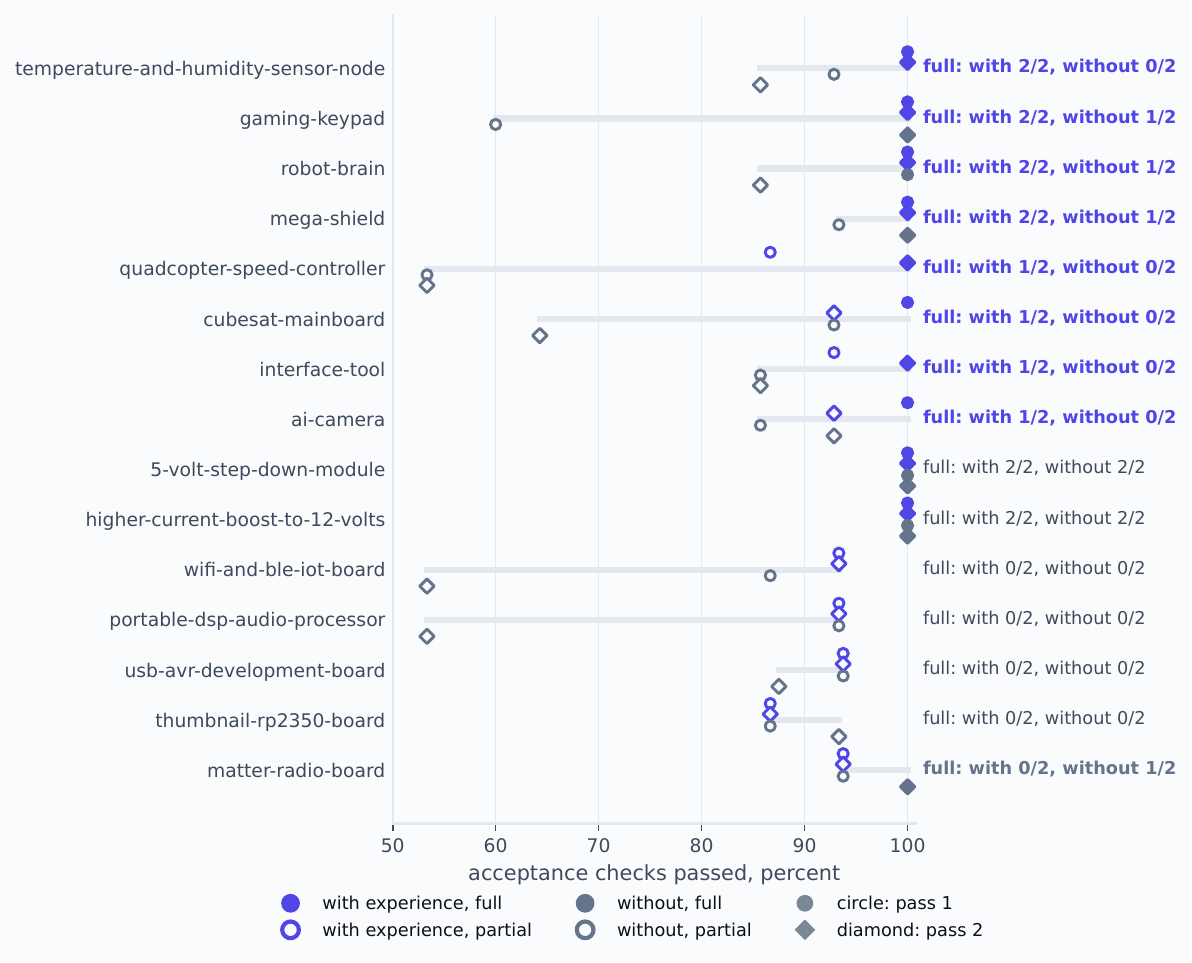}
  \caption{\textbf{The fifteen test boards, with and without experience.} Each row is one board.
  The upper pair of markers are the two runs with experience; the lower pair are the two runs
  without. The horizontal position is the share of checks passed. Filled markers are full runs.
  Circles are the first pass and diamonds the second.}
  \label{fig:pairs}
\end{figure}

For each board we took the share of its runs that were full, with and without experience. The
share was higher with experience for 8 boards, lower for 1 and equal for 6
(Fig.~\ref{fig:pairs}). A two-sided exact Wilcoxon signed-rank test on these paired shares, fixed
in the plan before the second pass, gives $p = 0.035$. The share of individual checks passed
tells the same story: 96.2\% with experience against 85.9\% without. It was higher with
experience for 11 of the 13 boards that differed ($p = 0.002$). Neither pass alone reaches
significance at the 5\% level, because each has only five boards whose outcome differs between
conditions.

\begin{table}[tbp]
  \centering
  \caption{\textbf{Outcomes of the test runs in experiment 1.} Full: every mandatory check passed.
  Tests compare the two conditions board by board, two-sided.}
  \label{tab:exp1}
  \begin{tabular}{lcccc}
    \toprule
    & \multicolumn{2}{c}{Full boards} & \multicolumn{2}{c}{Checks passed} \\
    & With experience & Without & With experience & Without \\
    \midrule
    Pass 1 & 8 of 15 & 3 of 15 & 96.0\% & 87.9\% \\
    Pass 2 & 8 of 15 & 5 of 15 & 96.4\% & 83.9\% \\
    Both passes & 16 of 30 & 8 of 30 & 96.2\% & 85.9\% \\
    \midrule
    Test, both passes & \multicolumn{2}{c}{Wilcoxon, $p = 0.035$} & \multicolumn{2}{c}{Wilcoxon, $p = 0.002$} \\
    \bottomrule
  \end{tabular}
\end{table}

Single runs varied. Eight of the thirty board and condition pairs changed outcome between the two
passes, four in each condition. The gap between conditions, however, did not reverse in any pass.

\subsection*{Experience removed the errors the agent could see}

\begin{figure}[tbp]
  \centering
  \includegraphics[width=\linewidth]{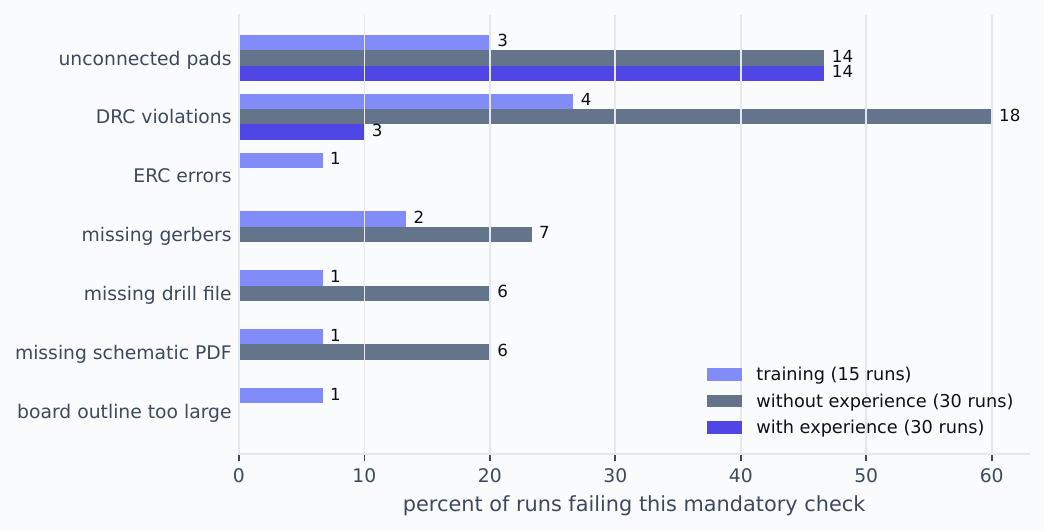}
  \caption{\textbf{Why partial boards were partial.} Each bar is the share of runs in a condition
  that failed a mandatory check; the count is at its end. A run can fail several checks. Training
  had 15 runs; each test condition had 30.}
  \label{fig:failures}
\end{figure}

Figure~\ref{fig:failures} shows which mandatory checks the partial boards failed. Without
experience, 18 of 30 runs ended with design rule violations, such as holes placed too close
together or ground pads with too few connections to the copper pour. With experience, 3 of 30 did.
Without experience, 7 runs also ended without the manufacturing files; with experience, none did.
One kind of failure did not change: 14 runs in each condition left at least one pad unconnected.
An exploratory test of each kind of failure, paired by board and corrected for testing several
kinds at once (Benjamini--Hochberg false discovery rate), confirms the drop in design rule
violations: all 10 boards whose rate differed failed less often with experience ($q = 0.010$).
The drops in missing files point the same way but are not significant after the correction
($q = 0.078$), and unconnected pads show no change ($q = 1.0$). The design rule check that the agent calls inside Pallas14 does not report
unconnected pads, while the final checker does. The agent knew this. By a simple text search, 44 of
the 60 final replies mention unconnected pads together with this limit or a check made by hand.

\subsection*{How the agent used its experience}

\begin{figure}[tbp]
  \centering
  \includegraphics[width=0.92\linewidth]{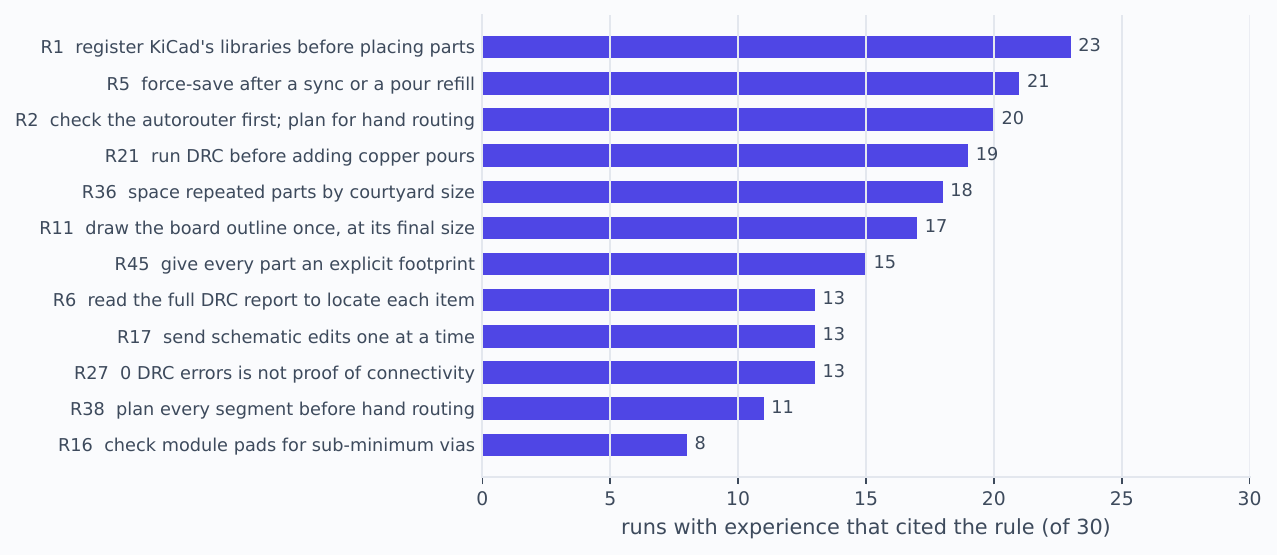}
  \caption{\textbf{The rules the agent used.} The twelve library rules cited most often by the 30
  runs with experience, with each rule in short form. A rule counts once per run. None of the 30
  runs without experience cited any rule.}
  \label{fig:rules}
\end{figure}

The runs with experience did not only have the library; they used it. All 30 of them cited
library rules by number in their reasoning or replies, on average 9.1 different rules per run
(Fig.~\ref{fig:rules}). None of the 30 runs without experience cited a rule, which shows that the
count is not an artefact of part names such as resistor R1. The rules cited most often are about
procedure, not about any one board. R1 registers KiCad's libraries before any part is placed.
R5 forces a save after the board is refilled. R2 checks whether the automatic router is
available and, when it is not, plans the placement for routing by hand. R21 runs the design rule
check once before the copper pours are added, so that routing errors and pour errors are not
confused.

\begin{figure}[tbp]
  \centering
  \begin{minipage}[t]{0.49\linewidth}
    \centering
    \includegraphics[width=\linewidth]{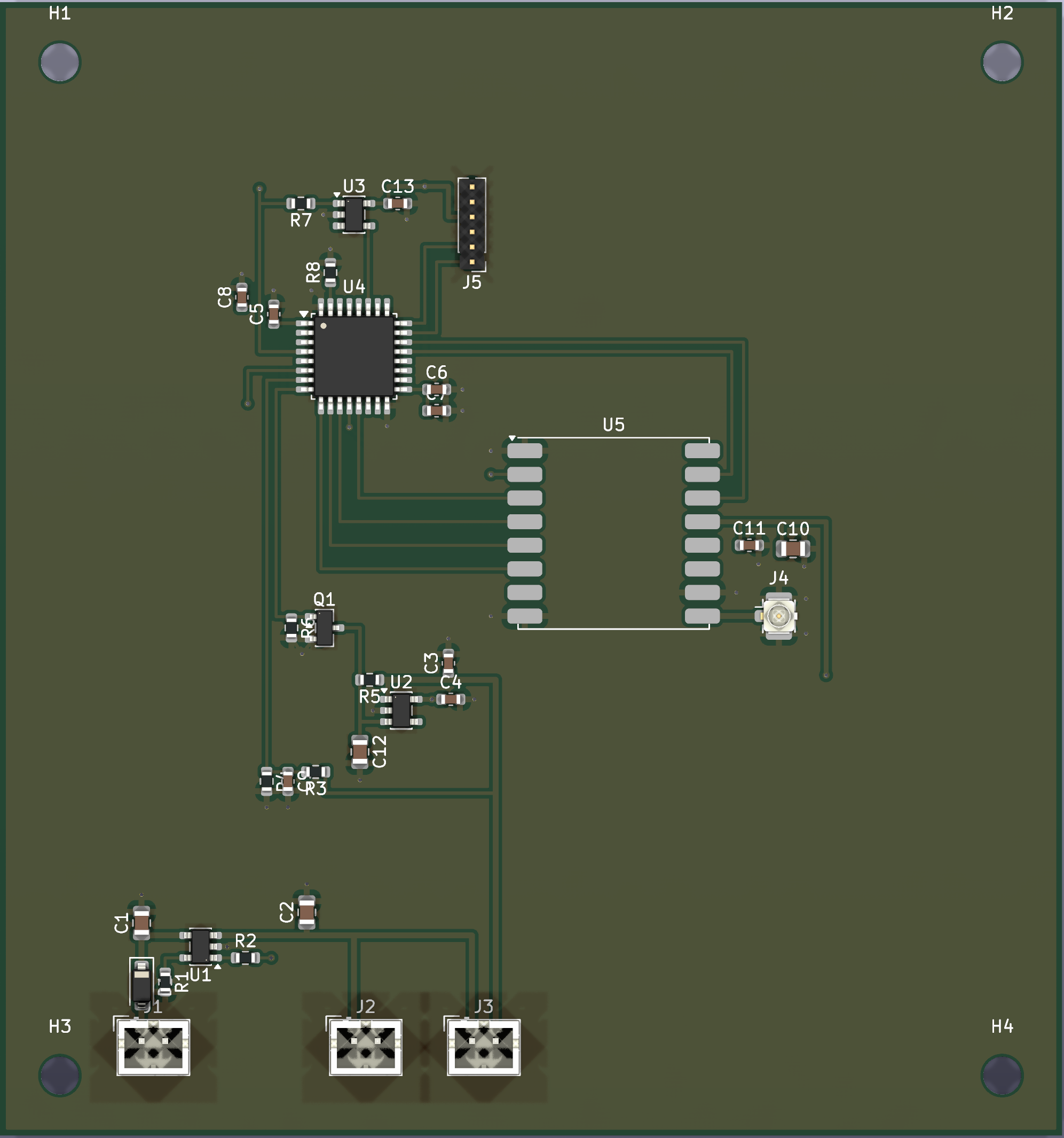}\\[2pt]
    \small (a) With experience (E15): full, 14 of 14 checks
  \end{minipage}\hfill
  \begin{minipage}[t]{0.49\linewidth}
    \centering
    \includegraphics[width=\linewidth]{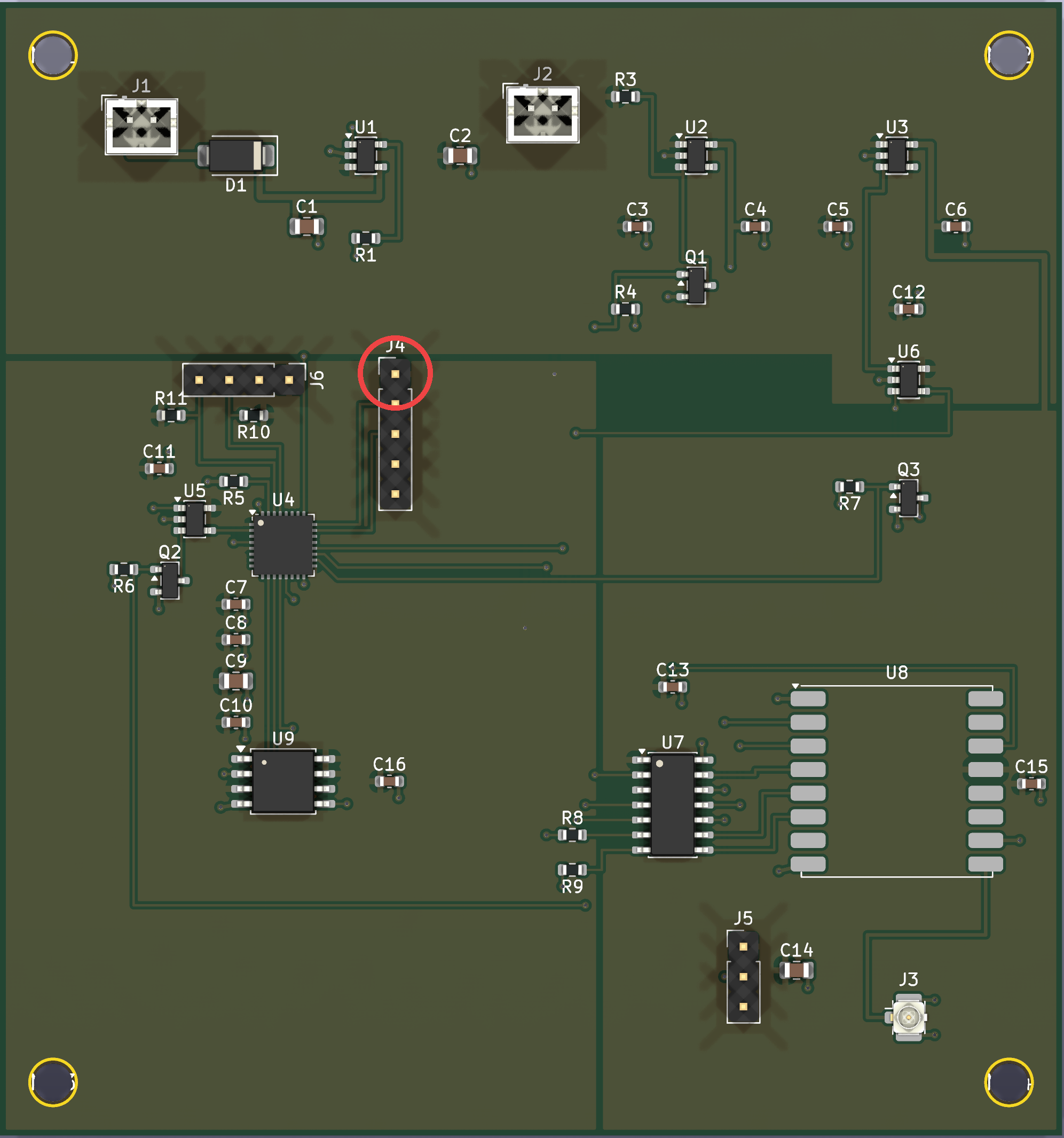}\\[2pt]
    \small (b) Without experience (B15): partial, 13 of 14 checks
  \end{minipage}
  \caption{\textbf{The same cubesat request, built by the agent with and without experience.} Top
  views rendered by KiCad from the agents' own board files, first pass. The board without
  experience failed the design rule check on one pad with too few connections to its pour
  (a starved thermal relief), circled: pad 1 of J4 on the 3.3~V supply. Library rules R6 and R7
  address this error.}
  \label{fig:boards}
\end{figure}

The cubesat main board shows the difference in a single case (Fig.~\ref{fig:boards}). With
experience, the agent read the write-up of the most similar training run, a PocketQube satellite
board, and ran the design rule check before adding the pours, as R21 advises. Its board passed
all 14 checks in the first pass; in the second pass the same request with experience missed one
check, an unconnected pad. Without experience, the agent placed and routed its own board, but one
pad of connector J4 on the 3.3~V supply was left with a single thin connection to an isolated
island of the 3.3~V copper pour. The word ``starved'',
which KiCad uses for this error, appears 26 times in that run's trace as the agent tried to clear
it. The board ended partial, with 13 of 14 checks. The library holds two rules for exactly this
error, R6 and R7, both learned in training.

\subsection*{Effort, circular work and cost}

The runs with experience did less work for a better result. They made fewer tool calls on average
(399 against 451), fewer for 12 of the 15 boards (Wilcoxon, $p = 0.03$). They also hit fewer tool
errors (2.0 against 6.1 per run; 9 of the 11 boards that differed, $p = 0.08$). We also counted
calls that exactly repeated an earlier call, with the same tool and the same input, as a measure of
circular work. This measure was not in the plan and is exploratory. Such repeats made up 10.7\% of
calls with experience and 11.7\% without, and the paired difference was not significant
($p = 0.48$). No run in either condition ended by asking a person a question. The runs with
experience read the repository between one and four times each.

\begin{figure}[tbp]
  \centering
  \includegraphics[width=\linewidth]{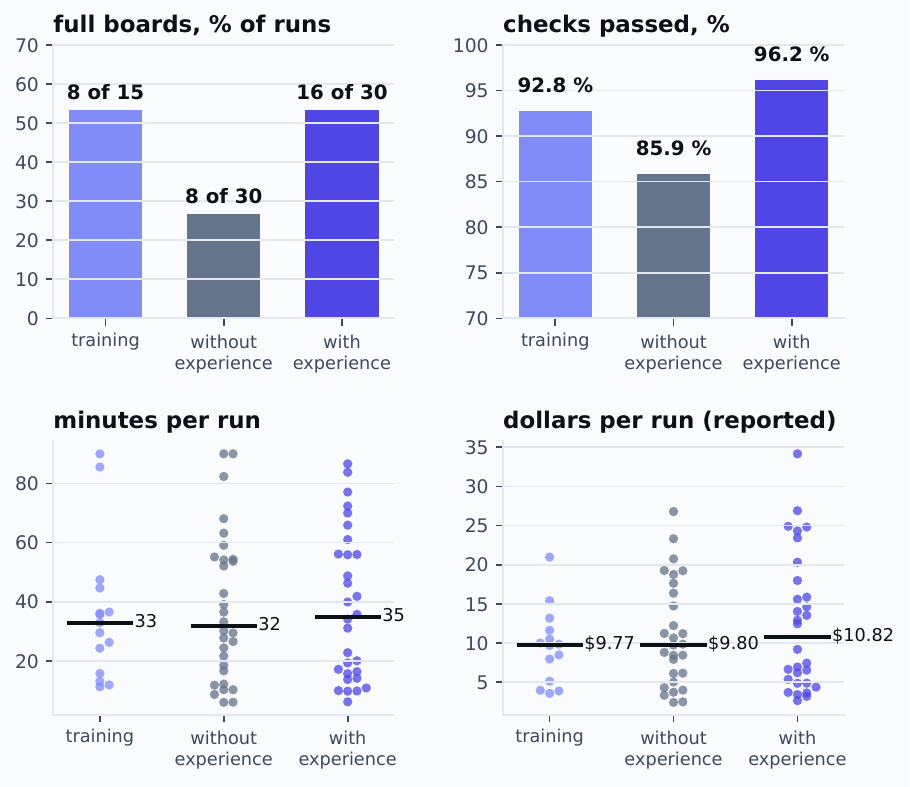}
  \caption{\textbf{Outcome, checks, time and cost by condition.} Training (15 runs), without
  experience (30 runs) and with experience (30 runs). In the two right panels each dot is one run
  and the black bar is the median. Runs that reached the time limit reported no cost and are left
  out of the cost panel.}
  \label{fig:condition}
\end{figure}

Time and cost changed little (Fig.~\ref{fig:condition}). The median run took 35 minutes with
experience and 32 without. The median cost was \$10.82 against \$9.80, because the library is
carried in the agent's prompt on every turn. Two runs without experience reached the 90-minute
limit; none with experience did.

\subsection*{The five servers work alone and hand designs to each other}

\begin{figure}[tbp]
  \centering
  \includegraphics[width=0.9\linewidth]{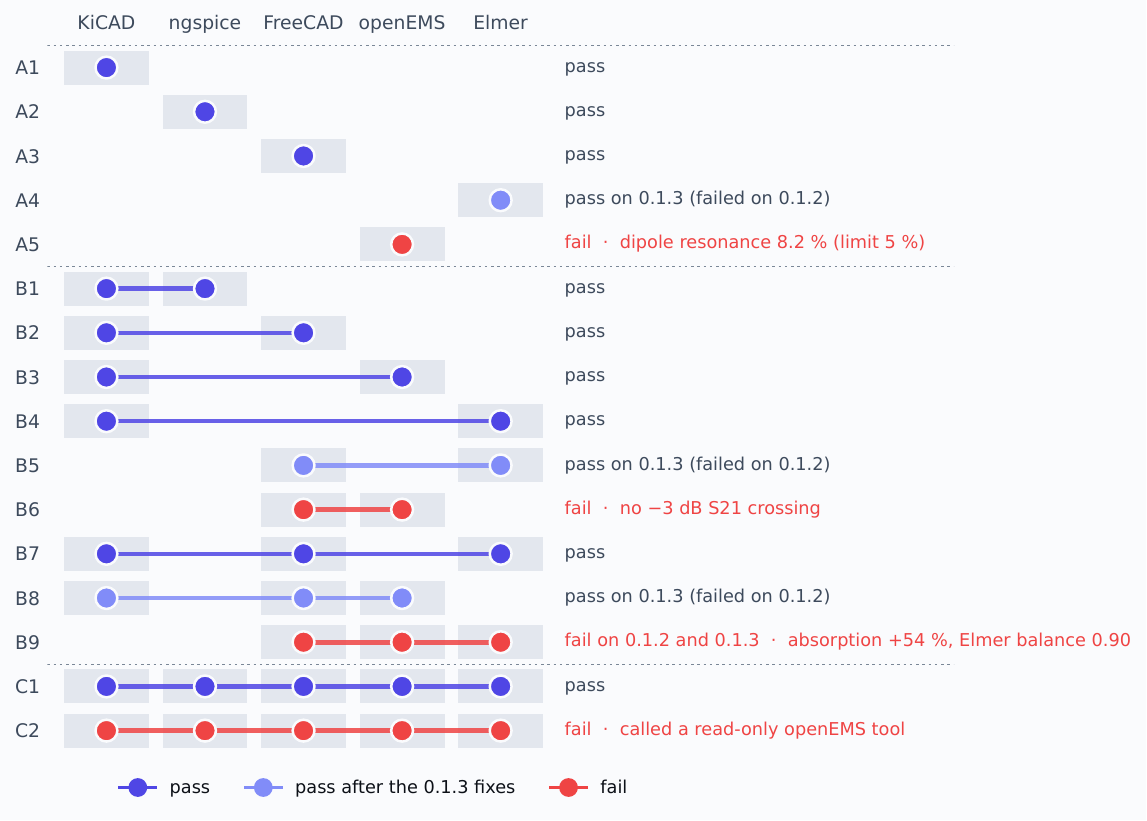}
  \caption{\textbf{The sixteen tasks of experiment 2.} Each row is a task. Dots mark the servers the
  task uses, and a line joins them to show they ran in the same task; Fig.~\ref{fig:flow} shows the
  files that actually passed between programs in C1. Light indigo marks tasks that passed after
  the four defects were fixed; red marks failures. Part A uses one server, part B two or three,
  part C all five.}
  \label{fig:exp2}
\end{figure}

Experiment 2 tested sixteen tasks with pass rules fixed in advance. Five tasks used one server
each. Nine used two or three servers that pass files between them. Two used all five. Every task
started with empty experience repositories, so this experiment tests the servers and the
hand-offs, not experience. On the first build, 9 of the 16 tasks passed. Four failures were traced
to defects in Pallas14; after these were fixed, three of those tasks passed when run again, so 12 of
the 16 tasks passed in all (Fig.~\ref{fig:exp2}).

\begin{figure}[tbp]
  \centering
  \includegraphics[width=\linewidth]{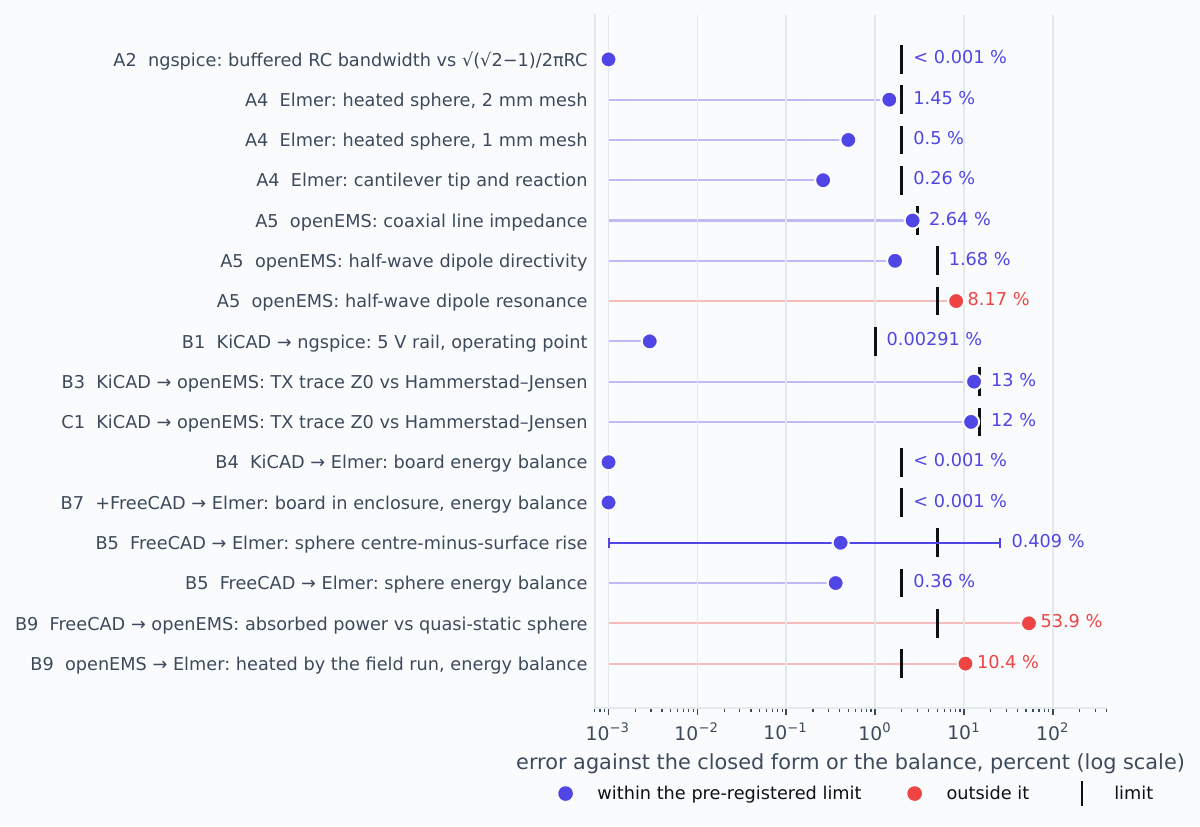}
  \caption{\textbf{How close each tool came to the closed-form answer.} Each value is read from the
  solver's own result file. Black bars mark the limit fixed before the runs. The error bar on B5
  reflects the tool's 0.01~$^\circ$C rounding of a 0.02~K temperature rise.}
  \label{fig:accuracy}
\end{figure}

Where a closed-form answer exists, the tools came close to it (Fig.~\ref{fig:accuracy}). The
ngspice bandwidth of a buffered RC filter was within 0.2\% of theory. Elmer reproduced a heated
sphere within 1.5\% on a 2~mm mesh and 0.5\% on a 1~mm mesh, and a loaded cantilever within
2\%. openEMS reproduced the impedance of a coaxial line within 2.7\%. A regulator drawn in KiCad and
simulated in ngspice gave its 5~V output within 0.003\%. A board trace exported from KiCad to
openEMS gave an impedance within 13\% of the closed form. Board heat models in Elmer, built from
KiCad and from a FreeCAD enclosure, balanced their energy exactly.

\subsection*{One request through five programs}

\begin{figure}[tbp]
  \centering
  \begin{minipage}[t]{0.43\linewidth}
    \centering
    \includegraphics[width=\linewidth]{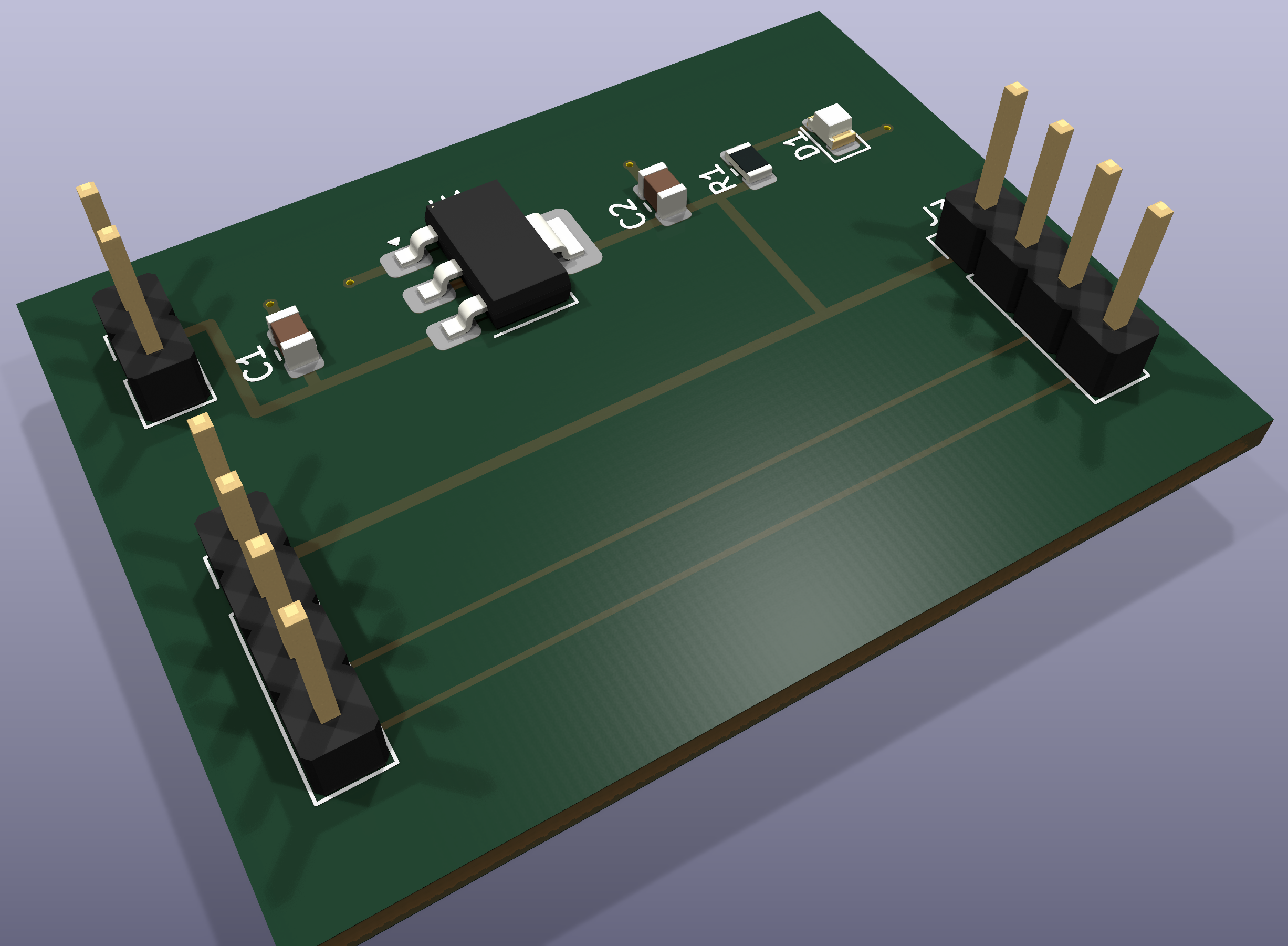}\\[2pt]
    \small (a) KiCad: the routed board
  \end{minipage}\hfill
  \begin{minipage}[t]{0.55\linewidth}
    \centering
    \includegraphics[width=\linewidth]{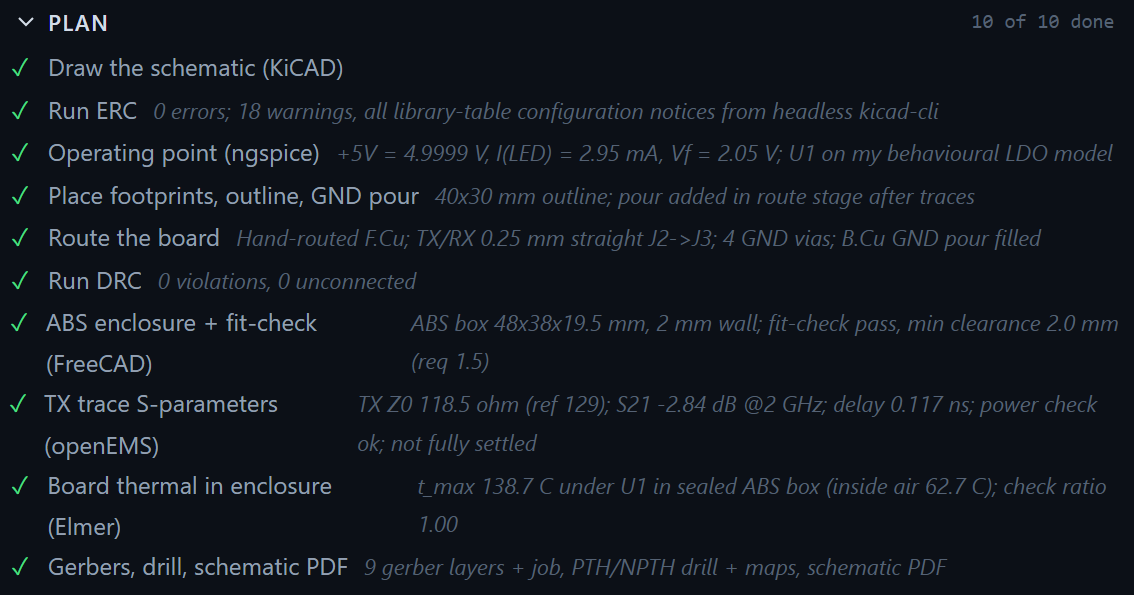}\\[2pt]
    \small (b) The agent's plan, each stage with its result
  \end{minipage}\\[8pt]
  \begin{minipage}[t]{0.55\linewidth}
    \centering
    \includegraphics[width=\linewidth]{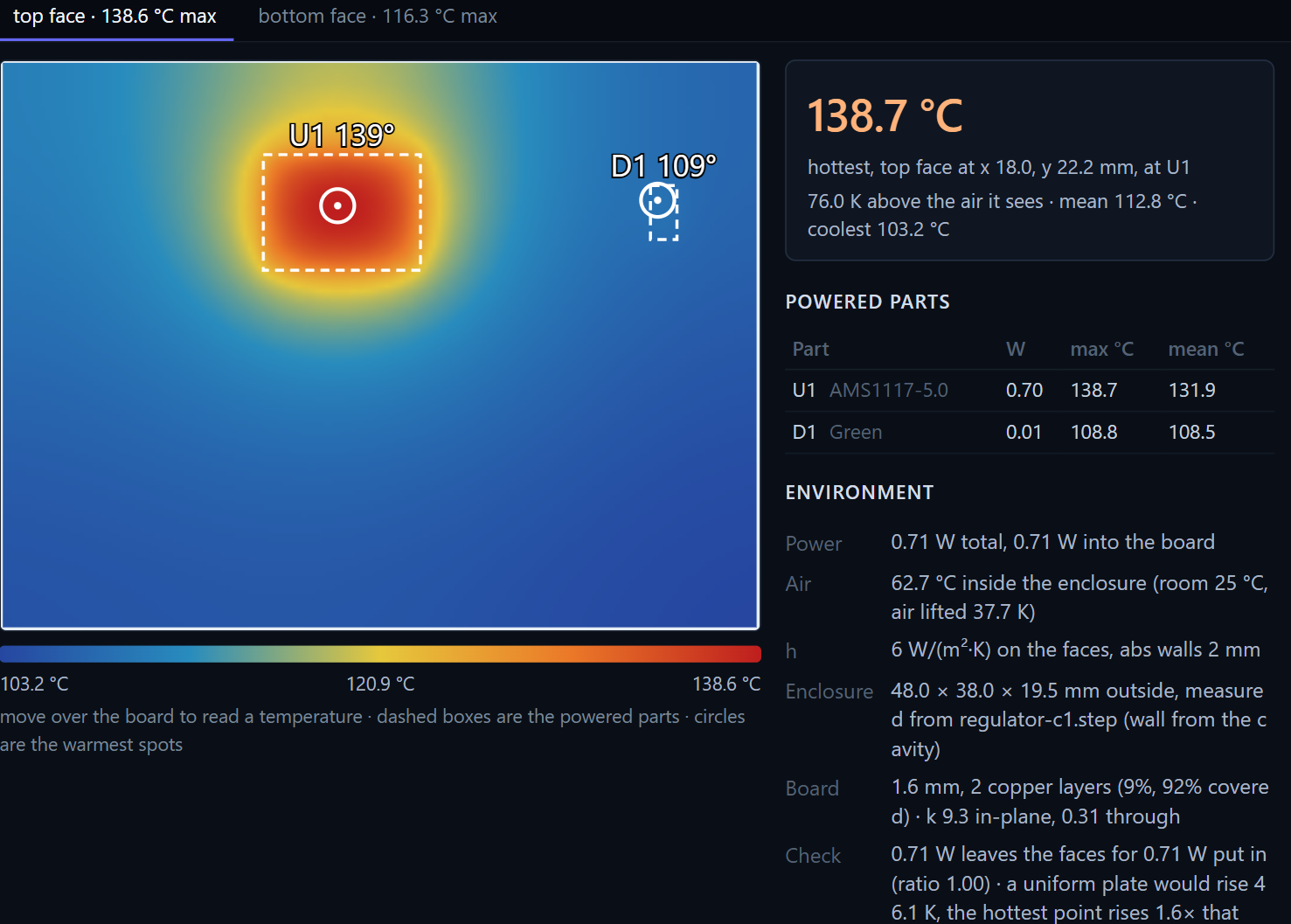}\\[2pt]
    \small (c) Elmer: the board's heat inside the FreeCAD enclosure
  \end{minipage}\hfill
  \begin{minipage}[t]{0.43\linewidth}
    \centering
    \includegraphics[width=\linewidth]{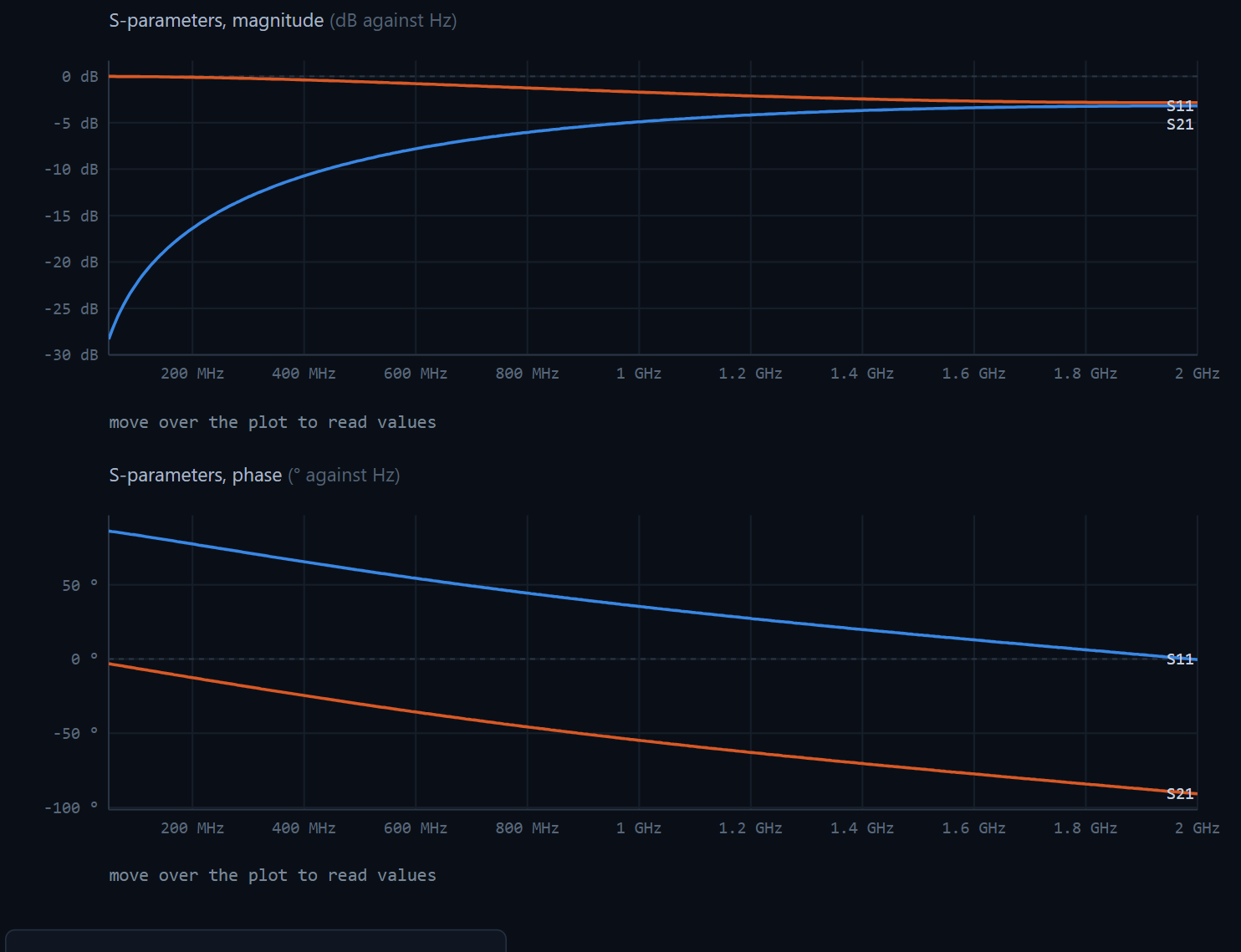}\\[2pt]
    \small (d) openEMS: the serial trace
  \end{minipage}
  \caption{\textbf{One request through five programs (task C1).} (a) The board the agent laid out,
  rendered by KiCad. (b) The plan the agent wrote and completed, as Pallas14 shows it, with the
  headline number of each stage: ngspice's 5~V rail, the design rule check, FreeCAD's enclosure
  and fit check, openEMS's 118.5~$\Omega$ trace and Elmer's 138.7~$^\circ$C hot spot. (c) Elmer's
  temperature map of the board's top face in the sealed enclosure. (d) openEMS's reflection (S11)
  and transmission (S21) of the trace up to 2~GHz, in magnitude and phase. Panels (b) to (d) are taken from the
  application's own views of the run's result files.}
  \label{fig:c1}
\end{figure}

\begin{figure}[tbp]
  \centering
  \includegraphics[width=0.95\linewidth]{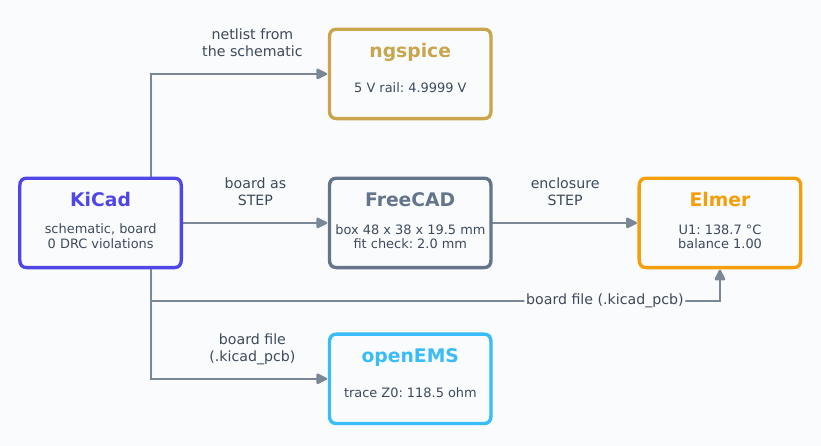}
  \caption{\textbf{The files that passed between the five programs in task C1.} Each arrow is a file
  one program wrote and the next one read, with no person copying or converting it. Each box gives
  the program's simulated result in this run.}
  \label{fig:flow}
\end{figure}

\begin{figure}[tbp]
  \centering
  \includegraphics[width=0.95\linewidth]{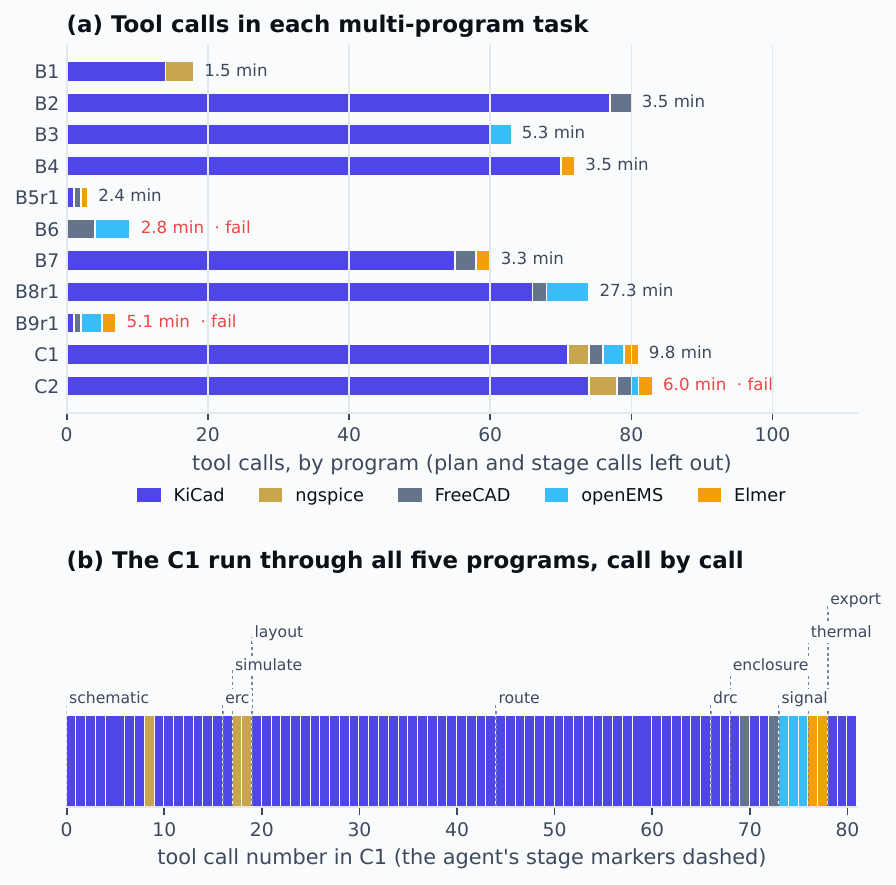}
  \caption{\textbf{How the runs across programs went.} (a) For each task with two or more
  programs, the tool calls split by the program they drove, with the run time; plan and stage
  calls are left out. (b) The C1 run call by call, coloured by program, with the stage markers the
  agent set as it went.}
  \label{fig:multitool}
\end{figure}

In the main end-to-end task (C1), one request took a 12~V to 5~V regulator board through all five
programs (Fig.~\ref{fig:c1}). The agent first wrote a plan of ten stages and then worked through
it in order, marking each stage as it started and finished (Fig.~\ref{fig:multitool}b). It drew the
schematic in KiCad and passed the electrical rule check. It exported the schematic to an ngspice
netlist and found the 5~V rail at 4.9999~V. It placed and routed the board by hand, added a ground
pour on the bottom layer and passed the design rule check with no violations and no unconnected
pads. It then sent the routed board to FreeCAD, which built a 48 by 38 by 19.5~mm ABS enclosure
with 2~mm walls and confirmed a clearance of 2.0~mm around the board, against the 1.5~mm required.
The same board file went to openEMS, which gave the serial trace a simulated characteristic
impedance of 118.5~$\Omega$. Finally, Elmer read both the board and the enclosure file and
simulated the regulator at 138.7~$^\circ$C, with the air inside the sealed box at 62.7~$^\circ$C
and the energy balance closed. Figure~\ref{fig:flow} shows the files that passed between the
programs. All nine pass rules held, and no person touched the files between steps. The run took 9.8
minutes and cost \$2.53.

The run also shows the agent handling trouble on its own. A dialog blocked FreeCAD's window, so the
agent built the enclosure with FreeCAD running without a window. It reported that the openEMS
field had not fully settled at the end of the simulation, rather than hiding it. At the end it
listed five lessons for the next run, such as raising the openEMS step limit and never quoting a
thermal result for a sealed box without the rise of the air inside it.

Figure~\ref{fig:multitool}a shows how the work divided across programs in every task that used
more than one. Building and routing the board takes most of the effort: KiCad drew 55 to 77 tool
calls in each task that routed a board. Each hand-off to another program took two to six calls, because
the file passes directly and the receiving server reads it itself. In C1, 71 of the 81
calls that drove a program went to KiCad, 3 to ngspice, 2 to FreeCAD, 3 to openEMS and 2 to Elmer.
The longest task, B8 (27 minutes), was long because of the openEMS field solver, not the hand-offs.
The agent made four field-run calls on the board and its enclosure. An early run failed its power
check and was set aside, and a later run with a finer mesh closed the balance.

\begin{figure}[tbp]
  \centering
  \includegraphics[width=\linewidth]{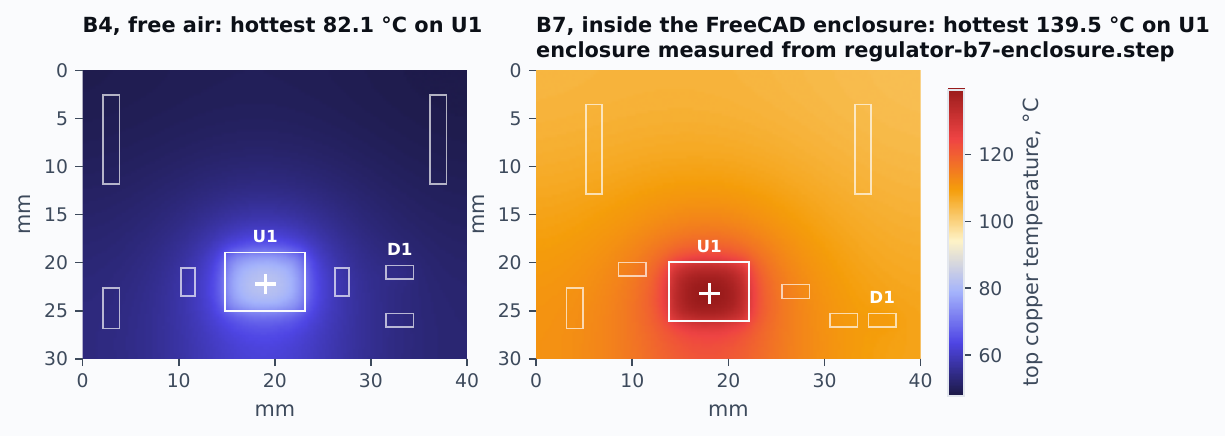}
  \caption{\textbf{The regulator board in free air and in its enclosure.} Elmer's simulated
  temperature of the top copper, with 0.7~W in the regulator U1. The two boards come from separate
  runs of the same request and differ in layout. Left, B4: the board in free air. Right, B7: the
  board inside the enclosure FreeCAD built, which Elmer measured from FreeCAD's STEP file. Outlines mark
  the parts. Energy balance 1.00 in both.}
  \label{fig:thermal}
\end{figure}

The enclosure changes the thermal result, which is why the hand-off from FreeCAD to Elmer matters.
Tasks B4 and B7 asked for the same regulator board with 0.7~W in the regulator, but the agent
routed each board in its own run, so the two layouts differ. In free air (B4), the simulated peak
was 82.1~$^\circ$C. Inside the enclosure that FreeCAD built (B7), it was 139.5~$^\circ$C, and Elmer
found the still air in the box 37.7~K above the room (Fig.~\ref{fig:thermal}). Most of the
difference comes from the warmer air, although the two layouts also differ. An analysis of the board
alone would have missed the enclosure's effect.

Four tasks failed. In A5, the openEMS half-wave dipole resonated 8.2\% away from theory, against a
5\% rule; the tool's own check allows 10\%. In B6, openEMS found the cutoff of a rectangular
waveguide at the right frequency, but the transmission curve never crossed the $-3$~dB level the
rule asked for. In B9, the file transfer worked, but the power that openEMS found absorbed in a sphere was 54\%
above the quasi-static answer, and the Elmer heat model built from that power inherited the error
and lost 10\% of its energy balance. The chain of programs carries numerical errors forward as
faithfully as it carries files. In C2,
the board had no ground plane, so the agent correctly skipped the electromagnetic analysis.
Before deciding, however, it called a read-only openEMS tool, which the rule did not allow.

The experiment also exposed four defects in the environment. A heat source was never written into
the detailed Elmer model, openEMS read a solid body from a STEP file as a hollow shell, a plane
wave was scaled wrongly, and every tool call was cut off after ten minutes. These were fixed in
the next build, and three of the affected tasks (A4, B5 and B8) passed when run again. B9 was also run again and
still failed on accuracy, as reported above. The first, failed runs are kept in the record.

\section*{Discussion}

The first experiment supports the main part of our hypothesis. An agent that read the
experience of fifteen earlier boards finished twice as many new boards in full as the same agent
without it, and the gain held in both passes. The experience was written by the agent itself, in
plain language, without changes to the model. In this it follows earlier agents that learn from
reflections, insights or stored workflows rather than from new
weights\cite{shinn2023reflexion,zhao2024expel,wang2025awm}. The difference is where the memory
lives. Here it belongs to the tool, not to the agent or the task, and it carried over to boards
the agent had never built.

The pattern of failures shows how the experience helped. An exploratory test of each kind of
failure, corrected for multiple comparisons, singles out design rule violations as the failure that
experience reduced. It removed most design rule violations
and every missing manufacturing file, but it left unconnected pads untouched. These are not
random. The design rule check that the agent can call reports violations, so the agent can see a
violation, look up a rule and fix it. The same check does not report unconnected pads, so the
agent can only check them by hand, and the experience did not change how often that hand check
failed. The library even held a rule for this blind spot, R27, which warns that zero design rule
errors is not proof of connectivity, and 13 runs with experience cited it. A rule can tell the agent
to look, but it cannot replace a check the tool does not make. Experience therefore helped where
the tool gave the agent a signal to act on. This
agrees with the finding that models correct their own mistakes poorly without an outside
signal\cite{huang2024selfcorrect}. It also suggests two complementary ways to improve such
agents: record what the agent learns, and make the tools report every condition the final test
will check.

The second part of the hypothesis, about circular work and human help, is only partly supported.
Runs with experience made fewer tool calls and met fewer tool errors, which points to less trial
and error. But they repeated earlier calls about as often as runs without experience, so exact
repetition, the loop reported in other agent studies\cite{liu2024agentbench,yang2024sweagent,cemri2025mast},
did not fall measurably. The question of human help could not be tested directly. Each run was a
single request that could not be answered, and no run in either condition ended with a question.
Instead, runs without experience more often ended with design rule errors they could not clear,
and several of their final replies asked the reader to fix these before manufacture. A design for this question would let the agent
ask, and count how often it does.

The second experiment shows that the hand-offs between programs work. Each hand-off took the agent
two to six tool calls, against 55 to 77 calls to build and route a board, because the receiving
server reads the file itself. The effort of a design lies in building the board, not in moving it
between programs. The hand-offs also carry errors: in B9 the openEMS result was 54\% high, and the
Elmer model built from it inherited the error. An automated chain therefore needs a check at each
step, not only at the end. One request carried a
regulator from schematic to simulation, board, enclosure, electromagnetic analysis and thermal
analysis, with no person between the steps. Most earlier engineering agents work inside a single
tool or a fixed flow\cite{wu2024chateda,lai2025analogcoder,ni2024mechagents}, or rely on an
engineer to steer the design\cite{blocklove2023chipchat}. The failures in this experiment were of
two kinds. Some were numerical: a dipole, a waveguide and an absorbing sphere fell outside strict
limits, and in the sphere task the error passed from openEMS into Elmer. Others were defects of
the environment itself, which appeared only when the programs ran together and were fixed between
runs. This matches the finding of MCP benchmarks that real servers expose problems that tests of
single functions do not\cite{luo2025mcpuniverse,wang2026mcpbench}. End-to-end tasks are therefore
worth running as tests of the tools, not only of the agent.

The cost of experience is small. The library is carried in the prompt, so the median run cost about
a tenth more, and the median time rose by three minutes. In exchange, the share of complete boards
doubled. Because the library is plain text, a person can also read it, correct it or share it
with another user of the same tool.

The study has clear limits. It used one model, one machine and fifteen test boards, each built
twice per condition. Single runs varied; eight board and condition pairs changed outcome between
passes, so one pass is not enough to judge an agent. The test boards were chosen to resemble the
training boards, so the result shows near transfer only. The training ran on an earlier build of
the environment than the tests, which differs only in how much of the library fits in the prompt.
Experience was tested for one program, KiCad; in the second experiment every repository started
empty, so experience across programs remains untested. The runs tested the whole library at once,
so they do not show which rules helped; runs with single rules removed would answer that. Automatic routing was not available on the
test machine, so every board was routed by the agent, step by step. Finally, the authors built the
environment. To limit bias, the cases, the conditions, the tests and the analysis were fixed in a
written plan before the first run, every run was scored by an automatic checker, and every record
is public.

Future work should follow from these limits. Experience should be built and tested for all five
programs and for designs that pass between them. Larger and more varied sets of boards, other
models and repeated runs would show how far the effect reaches. Letting the agent ask questions
would test whether experience reduces the need for human help, which this study could not measure.

\section*{Methods}

\subsection*{The Pallas14 environment}

Pallas14 is a desktop application for Windows. It gives an LLM agent five engineering programs,
each wrapped as an MCP server. KiCad~10 draws schematics and lays out printed circuit
boards\cite{kicad}; it is reached through an open-source KiCad MCP server with 189 tools. ngspice
simulates circuits\cite{ngspice}. FreeCAD builds solid models and enclosures and checks that a
board fits\cite{freecad}. Elmer solves thermal and structural problems by the finite element
method\cite{malinen2013elmer}. openEMS solves electromagnetic problems by the finite-difference
time-domain method\cite{liebig2013openems}. Gmsh meshes the solids that pass between
programs\cite{geuzaine2009gmsh}. The ngspice, Elmer and openEMS servers, and part of the FreeCAD
server, were written for Pallas14. The Elmer and openEMS servers also offer a reference check,
which runs a case with a known answer and reports the error.

The agent is Claude Opus 5.5 (\texttt{claude-opus-5-5}), reached through the Claude Agent SDK.
One model was used for every run. A system prompt describes each program, the order of a full
design and the files passed between programs. For the experiments, the application ran without
its window: \texttt{Pallas14.exe --run <file>} sends one request through the same back end that
the window uses, with the same prompt, tools and saved conversation. The agent could not ask
questions, because nobody could answer. Every prompt told it to make reasonable assumptions,
list them and carry on.

\subsection*{MCP experience}

Each MCP server has its own experience repository, a folder outside any project. It holds three
kinds of file. \texttt{PITFALLS.md} lists numbered rules. Each rule gives the evidence first and
then one sentence that starts with ``Do'' or ``Don't''. \texttt{RUNS.md} is a ledger with one row
per recorded run: the request, the outcome and a link to the write-up. The folder
\texttt{runs/} holds one write-up per run, with the request, what was built, the lessons learned
and a detailed record. Four tools let the agent list, read, write and edit these files, and
nothing else.

The application adds every rule, and the last ten ledger rows, to the end of the system prompt.
The agent is told to read the rules of a program before its first call to that program, and to
read the write-up of any earlier run that looks like the current request. When asked to record a
run, the agent writes the write-up, adds a ledger row and adds its new rules. Rules are merged,
not appended. A lesson that sharpens an existing rule rewrites that rule in place and keeps the
old evidence. Rules must stay general: they describe tool behaviour, ordering and arithmetic, not
the part numbers or sizes of one board. A run that crosses programs is recorded once in each
program's repository.

\subsection*{Cross-MCP transfer}

The programs form a small graph, and every edge is a file. The KiCad schematic is exported to an
ngspice netlist. The routed KiCad board goes to FreeCAD as a STEP solid, for the enclosure and the
fit check. The same board file goes to openEMS, which models a trace over the board's ground
pour, and to Elmer, which models the board's heat. The enclosure that FreeCAD saves goes to
Elmer as well, which measures its size and walls itself. Solids built in FreeCAD reach openEMS
and Elmer through Gmsh. No file is copied or retyped by hand. A stage is skipped, not failed,
when its program is missing, when the file it needs was not made, or when the board has nothing
for it, such as a board with no ground plane for openEMS. A skipped stage must not be filled with
estimates.

\subsection*{Experiment 1: the bank of board requests}

We built the cases from real boards that people have designed and published. We collected 161
board projects from public sources: every project listed in the KiCad ``Made with KiCad''
gallery (67 projects), and featured community projects, starter templates, development boards,
shields and power modules on the Flux design platform (94 projects). Manufacturer stack-up
templates and single-part libraries were left out, because they are design presets rather than
boards. The sources were read on 14 August 2026.

Each project became one request, written the way a person asks for a board in plain words. A
request states what the board must do, its main parts and interfaces and any fixed size or shape,
but it leaves the hard engineering choices unstated: packages, layer count, pin assignment,
decoupling, protection and connectors. The gap between what a request says and what a working
board needs is what the agent must close. Each request was given a difficulty tag (easy, medium
or hard) and one of fourteen categories, such as power and battery, motors and motion control, or
development boards and shields. The name of the original project was kept with each request for
the record, and it was removed from the text the agent received.

\begin{figure}[tbp]
  \centering
  \includegraphics[width=0.92\linewidth]{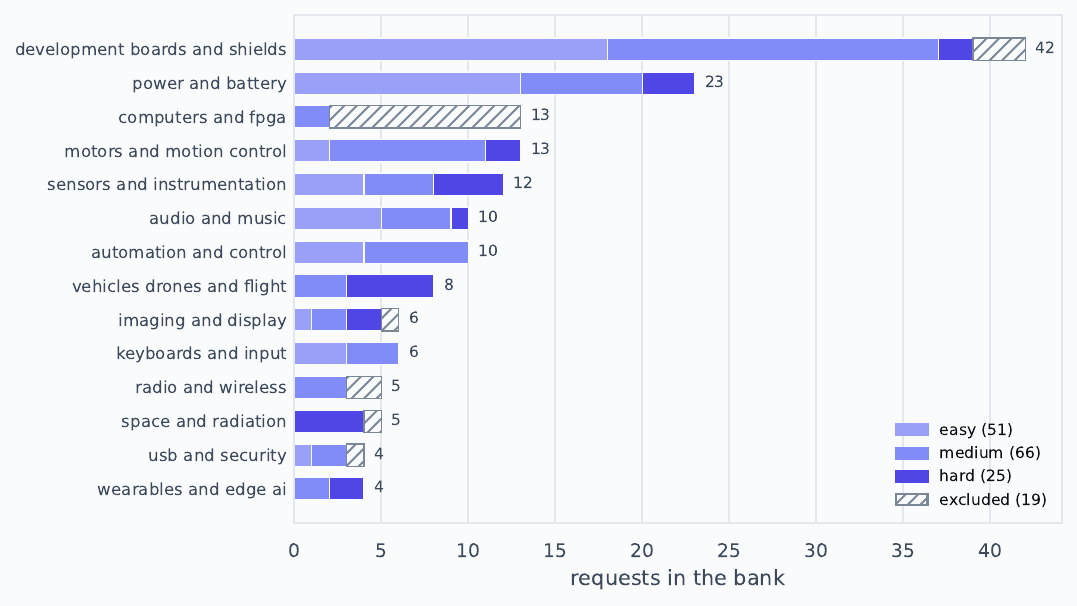}
  \caption{\textbf{The bank of board requests.} The 161 requests by category and difficulty, with
  the 19 excluded before any run hatched. Each request is based on a published board project.}
  \label{fig:bank}
\end{figure}

Nineteen requests were excluded before any run, by one rule read from the text: the board needs a
soldered memory bus, length matching, or controlled impedance on a stated dielectric. The tool
chain cannot express these features, so such a board would fail in every condition and add only
ties. This left 142 eligible requests: 51 easy, 66 medium and 25 hard (Fig.~\ref{fig:bank}).

\subsection*{Experiment 1: choosing the training and test boards}

The training and test boards had to be similar enough for experience to transfer, and the two
sets had to match in difficulty. We chose them by clustering, with a deterministic script and a
fixed seed. First, each request was described in three ways. Its text was turned into a sentence
embedding\cite{reimers2019sbert}. Its engineering features were read from the text with a fixed
vocabulary: the role of the board, the processor family, the power source and supply voltage, the
current class, high voltage, isolation, radio, analog front end, the interfaces named, the form
factor and the layer count. Its hardness was scored from six features: the difficulty tag, the
number of interfaces, the number of special demands, the current class, the compute class and the
length of the request.

The similarity of two requests combined the three: 0.3 times the cosine similarity of the
embeddings, 0.4 times the agreement of the engineering features, and 0.3 times the closeness of the
hardness scores. The weights were fixed before the script ran and were not tuned on any outcome.
Average-linkage clustering on this similarity was cut at 20 clusters, and single requests joined
their nearest cluster, which left 16 clusters of 2 to 42 requests.

\begin{figure}[tbp]
  \centering
  \includegraphics[width=\linewidth]{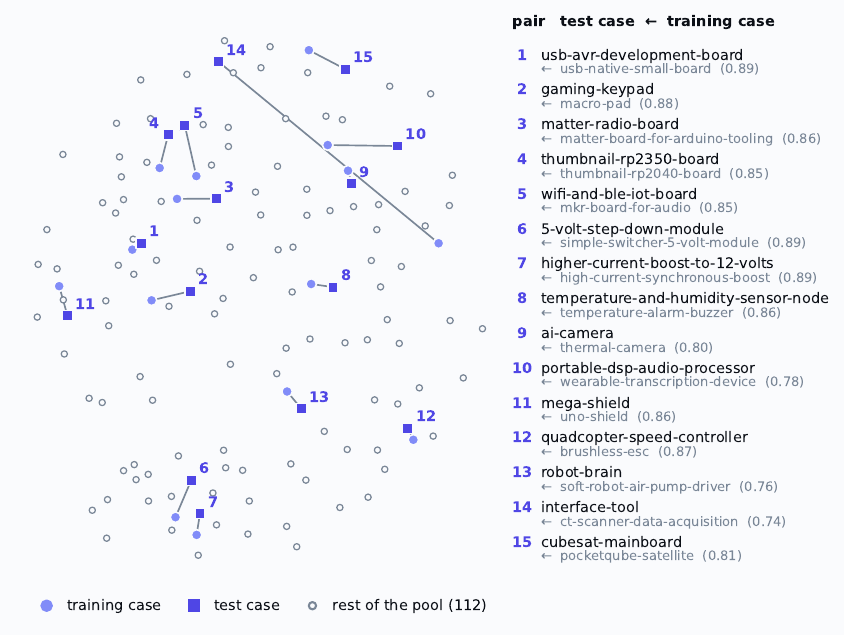}
  \caption{\textbf{The training and test boards on a map of the bank.} Each point is one of the 142
  eligible requests, placed by multidimensional scaling so that similar requests sit close
  together. A line joins the two members of each pair: a training case (circle) and its test case
  (square). The number is the pair's, as used for the test runs (pair 9 is runs E09 and B09). The
  list gives each pair with its similarity. Long lines are an artefact of flattening the
  similarities into two dimensions.}
  \label{fig:split}
\end{figure}

Fifteen pairs were then drawn. The pairs were first shared among the difficulty tags in proportion
to the eligible bank (5 easy, 7 medium and 3 hard), and then among the clusters by how many
requests of that tag each held. Inside a cluster and tag, the most similar pair was taken first,
and each request was used once. Two pairs with a similarity of 0.9 or more were skipped as the same
board described twice. Finally, a seeded coin sent one member of each pair to training and the
other to testing. The fifteen pairs came from 8 of the 16 clusters, with similarities from 0.74
to 0.89 (Fig.~\ref{fig:split}). The two sets match in difficulty by construction, and their mean
hardness scores were 0.347 for training and 0.372 for testing, against about 0.35 for the bank.
Each test board therefore resembles one training board, so the experiment measures near transfer.

\subsection*{Experiment 1: conditions and runs}

There were three conditions. In \emph{training}, the agent built the fifteen training boards in
order, starting from an empty repository, and recorded each run at the end. The library grew
from run to run and was frozen after the last one. In the condition \emph{without experience},
the KiCad repository was deleted before each run, and the application recreated it empty. In the
condition \emph{with experience}, the repository was replaced by the frozen library before each
run. The prompt also gained one sentence telling the agent to read the rules and the matching
write-ups. That sentence is part of the treatment. The runner hashed the repository before and
after every test run. No test run changed the library.

Every prompt asked for the whole board: the schematic, the electrical rule check, placement,
routing, the design rule check and the export of manufacturing files. Each run had a limit of
5,400 seconds and the application's limit of 200 turns. The two runs of each test board went back
to back, in a seeded order that alternated which condition came first, so that drift in the
model or the machine fell on both conditions. All runs used one Windows laptop, one at a time.
The automatic router was not available on this machine, so the agent routed every board itself.

Training ran on build 0.1.0 of Pallas14. That build cut the rules in the prompt at 24,000
characters, and the frozen library has 28,646. Before any test run, the limit was raised in
build 0.1.2, which carries the whole library; nothing else changed. All test runs used 0.1.2. The
plan fixed one run per test board and condition. After the first pass had been run and analysed,
a second pass of all thirty test runs was added, with the same build, library and prompts. The
pooled test below was fixed in the plan before the second pass began.

\subsection*{Experiment 1: acceptance tests}

After each run, a checker outside the agent tested the files the run left, using the KiCad
command-line tool. The generic mandatory checks were: the project, schematic and board files
exist; the board has at least three footprints, two nets and one track; the electrical rule
check reports no errors; the design rule check reports no violations and no unconnected items;
and the Gerber, drill and schematic files were exported. Task-specific checks came from each
request, such as a layer count, a fixed outline or a named connector. A run was \emph{full} when
every mandatory check passed and \emph{partial} when a board existed but at least one mandatory
check failed. Other outcomes were defined for runs with no board, but none occurred. The checks
were written before the first run.

\subsection*{Experiment 2: tasks}

Experiment 2 had sixteen tasks, each with pass rules fixed before the runs. Part A tested one
program at a time against a known answer. A1 built a timer board in KiCad, judged by the checker
of experiment 1. A2 measured the bandwidth of two RC stages separated by an ideal buffer in
ngspice. A3 fit-checked a block in a FreeCAD enclosure at two clearances. A4 and A5 ran the
reference checks of Elmer and openEMS. Part B combined two or three programs along the edges of
the graph. These tasks used a 12~V to 5~V regulator board with a serial link, or simple solids
built in FreeCAD: a heated sphere, a rectangular waveguide and an absorbing sphere. The rules
compared each result with a closed form, such as the microstrip impedance of Hammerstad and
Jensen\cite{hammerstad1980microstrip}, or with a balance, such as the energy balance of a thermal
model. Part C sent the regulator board through all five programs. In C2 the board had no ground
plane, so the agent had to skip openEMS. Every task started with all five repositories empty.

An automatic checker applied each rule to the run's trace and to the result files the programs
wrote. A second script then read the result files directly, and we compared both against the
runs by hand. Runs that failed because of the environment were rerun under new names, and the
first runs were kept. After the first runs, four defects in Pallas14 were found and fixed in build
0.1.3, and the four tasks they affected were rerun on that build.

\subsection*{Statistical analysis}

The primary outcome was full success. For each test board, we took the share of its runs that
were full in each condition, and the difference between conditions. We tested these paired
differences with a two-sided exact Wilcoxon signed-rank test\cite{wilcoxon1945}. Boards with no
difference were dropped, tied ranks received their mean rank, and the $p$ value was computed by
listing every assignment of signs. For each pass alone, where each difference is $-1$, $0$ or
$+1$, we report the exact sign test. The share of checks passed was compared in the same way. As
an exploratory measure of circular work, we counted tool calls that repeated an earlier call in
the same run, with the same tool and the same input. Also as an exploratory analysis, added after
the results were seen, we tested each kind of mandatory check failure separately in the same
paired way, and adjusted the $p$ values for the number of checks tested with the Benjamini and
Hochberg false discovery rate\cite{benjamini1995fdr}. All tests were two-sided at the 5\% level.

\subsection*{Records}

Every run left a folder with its prompt, the report the application wrote, the full trace of the
agent's messages and tool calls, the checker's result and the files the agent made. A ledger
holds one row per run, with the outcome, the checks, the number of tool calls and errors, the
time, the tokens and the cost the vendor reported, and the hashes of the prompt, the trace and
the experience repository before and after the run. Home-folder paths were removed from every
file before release. Each change to the plan after the first run is listed, with its date and
reason, in the plan documents of the companion repository.

\section*{Data availability}
Every run of both experiments is kept in the companion repository: the prompt, the full trace of
the agent's messages and tool calls, the application's report, the checker's result, the files the
agent made, and a ledger with times, tokens and costs. The repository also holds the bank of board
requests, the split, the frozen experience library, and the summaries and figures in this paper. It
will be made public at \url{https://github.com/amirbehbahanian/MyChipAgent-Paper} on publication.

\section*{Code availability}
The scripts that ran the experiments, checked the runs, computed the statistics and drew the figures
are in the same repository. Pallas14 is open source under the MIT licence. Its source code is in
the \texttt{source} folder of that repository, and its Windows installer is published, free of
charge, as a release of that repository, with its SHA256 hash. The source is version 0.1.3, the build used for the reruns of
experiment 2. The earlier builds differ from it in the ways Methods describes, and in the app icon.

\bibliographystyle{naturemag}
\bibliography{main}

\begin{thebibliography}{10}
\expandafter\ifx\csname url\endcsname\relax
  \def\url#1{\texttt{#1}}\fi
\expandafter\ifx\csname urlprefix\endcsname\relax\def\urlprefix{URL }\fi
\providecommand{\bibinfo}[2]{#2}
\providecommand{\eprint}[2][]{\url{#2}}

\bibitem{schick2023toolformer}
\bibinfo{author}{Schick, T.} \emph{et~al.}
\newblock \bibinfo{title}{Toolformer: Language models can teach themselves to
  use tools}.
\newblock In \emph{\bibinfo{booktitle}{Advances in Neural Information
  Processing Systems}}, vol.~\bibinfo{volume}{36} (\bibinfo{year}{2023}).

\bibitem{karpas2022mrkl}
\bibinfo{author}{Karpas, E.} \emph{et~al.}
\newblock \bibinfo{title}{{MRKL} systems: A modular, neuro-symbolic
  architecture that combines large language models, external knowledge sources
  and discrete reasoning}.
\newblock \emph{\bibinfo{journal}{arXiv preprint arXiv:2205.00445}}
  (\bibinfo{year}{2022}).

\bibitem{nakano2021webgpt}
\bibinfo{author}{Nakano, R.} \emph{et~al.}
\newblock \bibinfo{title}{{WebGPT}: Browser-assisted question-answering with
  human feedback}.
\newblock \emph{\bibinfo{journal}{arXiv preprint arXiv:2112.09332}}
  (\bibinfo{year}{2021}).

\bibitem{yao2023react}
\bibinfo{author}{Yao, S.} \emph{et~al.}
\newblock \bibinfo{title}{{ReAct}: Synergizing reasoning and acting in language
  models}.
\newblock In \emph{\bibinfo{booktitle}{International Conference on Learning
  Representations}} (\bibinfo{year}{2023}).

\bibitem{gao2023pal}
\bibinfo{author}{Gao, L.} \emph{et~al.}
\newblock \bibinfo{title}{{PAL}: Program-aided language models}.
\newblock In \emph{\bibinfo{booktitle}{Proceedings of the 40th International
  Conference on Machine Learning}}, vol. \bibinfo{volume}{202} of
  \emph{\bibinfo{series}{Proceedings of Machine Learning Research}},
  \bibinfo{pages}{10764--10799} (\bibinfo{year}{2023}).

\bibitem{wang2024codeact}
\bibinfo{author}{Wang, X.} \emph{et~al.}
\newblock \bibinfo{title}{Executable code actions elicit better {LLM} agents}.
\newblock In \emph{\bibinfo{booktitle}{Proceedings of the 41st International
  Conference on Machine Learning}}, vol. \bibinfo{volume}{235} of
  \emph{\bibinfo{series}{Proceedings of Machine Learning Research}}
  (\bibinfo{year}{2024}).

\bibitem{shen2023hugginggpt}
\bibinfo{author}{Shen, Y.} \emph{et~al.}
\newblock \bibinfo{title}{{HuggingGPT}: Solving {AI} tasks with {ChatGPT} and
  its friends in {Hugging Face}}.
\newblock In \emph{\bibinfo{booktitle}{Advances in Neural Information
  Processing Systems}}, vol.~\bibinfo{volume}{36} (\bibinfo{year}{2023}).

\bibitem{qin2024toolllm}
\bibinfo{author}{Qin, Y.} \emph{et~al.}
\newblock \bibinfo{title}{{ToolLLM}: Facilitating large language models to
  master 16000+ real-world {APIs}}.
\newblock In \emph{\bibinfo{booktitle}{International Conference on Learning
  Representations}} (\bibinfo{year}{2024}).

\bibitem{patil2024gorilla}
\bibinfo{author}{Patil, S.~G.}, \bibinfo{author}{Zhang, T.},
  \bibinfo{author}{Wang, X.} \& \bibinfo{author}{Gonzalez, J.~E.}
\newblock \bibinfo{title}{Gorilla: Large language model connected with massive
  {APIs}}.
\newblock In \emph{\bibinfo{booktitle}{Advances in Neural Information
  Processing Systems}}, vol.~\bibinfo{volume}{37} (\bibinfo{year}{2024}).

\bibitem{mialon2023augmented}
\bibinfo{author}{Mialon, G.} \emph{et~al.}
\newblock \bibinfo{title}{Augmented language models: a survey}.
\newblock \emph{\bibinfo{journal}{Transactions on Machine Learning Research}}
  (\bibinfo{year}{2023}).

\bibitem{qin2024toollearning}
\bibinfo{author}{Qin, Y.} \emph{et~al.}
\newblock \bibinfo{title}{Tool learning with foundation models}.
\newblock \emph{\bibinfo{journal}{ACM Computing Surveys}}
  \textbf{\bibinfo{volume}{57}} (\bibinfo{year}{2024}).

\bibitem{anthropic2024mcp}
\bibinfo{author}{{Anthropic}}.
\newblock \bibinfo{title}{Introducing the {Model Context Protocol}}.
\newblock
  \bibinfo{howpublished}{\url{https://www.anthropic.com/news/model-context-protocol}}
  (\bibinfo{year}{2024}).
\newblock \bibinfo{note}{Announcement, 25 November 2024. Specification at
  \url{https://modelcontextprotocol.io}}.

\bibitem{hou2025mcp}
\bibinfo{author}{Hou, X.}, \bibinfo{author}{Zhao, Y.}, \bibinfo{author}{Wang,
  S.} \& \bibinfo{author}{Wang, H.}
\newblock \bibinfo{title}{Model context protocol ({MCP}): Landscape, security
  threats, and future research directions}.
\newblock \emph{\bibinfo{journal}{arXiv preprint arXiv:2503.23278}}
  (\bibinfo{year}{2025}).

\bibitem{luo2025mcpuniverse}
\bibinfo{author}{Luo, Z.} \emph{et~al.}
\newblock \bibinfo{title}{{MCP-Universe}: Benchmarking large language models
  with real-world model context protocol servers}.
\newblock In \emph{\bibinfo{booktitle}{Advances in Neural Information
  Processing Systems}}, vol.~\bibinfo{volume}{38} (\bibinfo{year}{2025}).
\newblock \bibinfo{note}{{arXiv}:2508.14704}.

\bibitem{wang2026mcpbench}
\bibinfo{author}{Wang, Z.} \emph{et~al.}
\newblock \bibinfo{title}{{MCP-Bench}: Benchmarking tool-using {LLM} agents
  with complex real-world tasks via {MCP} servers}.
\newblock In \emph{\bibinfo{booktitle}{International Conference on Learning
  Representations}} (\bibinfo{year}{2026}).
\newblock \bibinfo{note}{{arXiv}:2508.20453}.

\bibitem{bran2024chemcrow}
\bibinfo{author}{M.~Bran, A.} \emph{et~al.}
\newblock \bibinfo{title}{Augmenting large language models with chemistry
  tools}.
\newblock \emph{\bibinfo{journal}{Nature Machine Intelligence}}
  \textbf{\bibinfo{volume}{6}}, \bibinfo{pages}{525--535}
  (\bibinfo{year}{2024}).

\bibitem{boiko2023coscientist}
\bibinfo{author}{Boiko, D.~A.}, \bibinfo{author}{MacKnight, R.},
  \bibinfo{author}{Kline, B.} \& \bibinfo{author}{Gomes, G.}
\newblock \bibinfo{title}{Autonomous chemical research with large language
  models}.
\newblock \emph{\bibinfo{journal}{Nature}} \textbf{\bibinfo{volume}{624}},
  \bibinfo{pages}{570--578} (\bibinfo{year}{2023}).

\bibitem{jimenez2024swebench}
\bibinfo{author}{Jimenez, C.~E.} \emph{et~al.}
\newblock \bibinfo{title}{{SWE-bench}: Can language models resolve real-world
  {GitHub} issues?}
\newblock In \emph{\bibinfo{booktitle}{International Conference on Learning
  Representations}} (\bibinfo{year}{2024}).

\bibitem{yang2024sweagent}
\bibinfo{author}{Yang, J.} \emph{et~al.}
\newblock \bibinfo{title}{{SWE-agent}: Agent-computer interfaces enable
  automated software engineering}.
\newblock In \emph{\bibinfo{booktitle}{Advances in Neural Information
  Processing Systems}}, vol.~\bibinfo{volume}{37} (\bibinfo{year}{2024}).

\bibitem{wu2024chateda}
\bibinfo{author}{Wu, H.} \emph{et~al.}
\newblock \bibinfo{title}{{ChatEDA}: A large language model powered autonomous
  agent for {EDA}}.
\newblock \emph{\bibinfo{journal}{IEEE Transactions on Computer-Aided Design of
  Integrated Circuits and Systems}} \textbf{\bibinfo{volume}{43}},
  \bibinfo{pages}{3184--3197} (\bibinfo{year}{2024}).

\bibitem{blocklove2023chipchat}
\bibinfo{author}{Blocklove, J.}, \bibinfo{author}{Garg, S.},
  \bibinfo{author}{Karri, R.} \& \bibinfo{author}{Pearce, H.}
\newblock \bibinfo{title}{{Chip-Chat}: Challenges and opportunities in
  conversational hardware design}.
\newblock In \emph{\bibinfo{booktitle}{2023 ACM/IEEE 5th Workshop on Machine
  Learning for CAD (MLCAD)}} (\bibinfo{year}{2023}).

\bibitem{lai2025analogcoder}
\bibinfo{author}{Lai, Y.} \emph{et~al.}
\newblock \bibinfo{title}{{AnalogCoder}: Analog circuit design via
  training-free code generation}.
\newblock In \emph{\bibinfo{booktitle}{Proceedings of the AAAI Conference on
  Artificial Intelligence}}, vol.~\bibinfo{volume}{39},
  \bibinfo{pages}{379--387} (\bibinfo{year}{2025}).

\bibitem{li2026pcbbench}
\bibinfo{author}{Li, J.} \emph{et~al.}
\newblock \bibinfo{title}{{PCB-Bench}: Benchmarking {LLMs} for printed circuit
  board placement and routing}.
\newblock In \emph{\bibinfo{booktitle}{International Conference on Learning
  Representations}} (\bibinfo{year}{2026}).

\bibitem{song2026pcbworld}
\bibinfo{author}{Song, H.} \emph{et~al.}
\newblock \bibinfo{title}{{PCBWorld}: A benchmark environment for
  engine-grounded {PCB} design automation}.
\newblock \emph{\bibinfo{journal}{arXiv preprint arXiv:2607.05915}}
  (\bibinfo{year}{2026}).

\bibitem{ni2024mechagents}
\bibinfo{author}{Ni, B.} \& \bibinfo{author}{Buehler, M.~J.}
\newblock \bibinfo{title}{{MechAgents}: Large language model multi-agent
  collaborations can solve mechanics problems, generate new data, and integrate
  knowledge}.
\newblock \emph{\bibinfo{journal}{Extreme Mechanics Letters}}
  (\bibinfo{year}{2024}).

\bibitem{liu2024agentbench}
\bibinfo{author}{Liu, X.} \emph{et~al.}
\newblock \bibinfo{title}{{AgentBench}: Evaluating {LLMs} as agents}.
\newblock In \emph{\bibinfo{booktitle}{International Conference on Learning
  Representations}} (\bibinfo{year}{2024}).

\bibitem{cemri2025mast}
\bibinfo{author}{Cemri, M.}, \bibinfo{author}{Pan, M.~Z.},
  \bibinfo{author}{Yang, S.} \emph{et~al.}
\newblock \bibinfo{title}{Why do multi-agent {LLM} systems fail?}
\newblock \emph{\bibinfo{journal}{arXiv preprint arXiv:2503.13657}}
  (\bibinfo{year}{2025}).

\bibitem{huang2024selfcorrect}
\bibinfo{author}{Huang, J.} \emph{et~al.}
\newblock \bibinfo{title}{Large language models cannot self-correct reasoning
  yet}.
\newblock In \emph{\bibinfo{booktitle}{International Conference on Learning
  Representations}} (\bibinfo{year}{2024}).

\bibitem{shinn2023reflexion}
\bibinfo{author}{Shinn, N.}, \bibinfo{author}{Cassano, F.},
  \bibinfo{author}{Gopinath, A.}, \bibinfo{author}{Narasimhan, K.} \&
  \bibinfo{author}{Yao, S.}
\newblock \bibinfo{title}{Reflexion: Language agents with verbal reinforcement
  learning}.
\newblock In \emph{\bibinfo{booktitle}{Advances in Neural Information
  Processing Systems}}, vol.~\bibinfo{volume}{36} (\bibinfo{year}{2023}).

\bibitem{zhao2024expel}
\bibinfo{author}{Zhao, A.} \emph{et~al.}
\newblock \bibinfo{title}{{ExpeL}: {LLM} agents are experiential learners}.
\newblock In \emph{\bibinfo{booktitle}{Proceedings of the AAAI Conference on
  Artificial Intelligence}}, vol.~\bibinfo{volume}{38},
  \bibinfo{pages}{19632--19642} (\bibinfo{year}{2024}).

\bibitem{wang2025awm}
\bibinfo{author}{Wang, Z.~Z.}, \bibinfo{author}{Mao, J.},
  \bibinfo{author}{Fried, D.} \& \bibinfo{author}{Neubig, G.}
\newblock \bibinfo{title}{Agent workflow memory}.
\newblock In \emph{\bibinfo{booktitle}{Proceedings of the 42nd International
  Conference on Machine Learning}}, vol. \bibinfo{volume}{267} of
  \emph{\bibinfo{series}{Proceedings of Machine Learning Research}}
  (\bibinfo{year}{2025}).

\bibitem{wang2024voyager}
\bibinfo{author}{Wang, G.} \emph{et~al.}
\newblock \bibinfo{title}{Voyager: An open-ended embodied agent with large
  language models}.
\newblock \emph{\bibinfo{journal}{Transactions on Machine Learning Research}}
  (\bibinfo{year}{2024}).

\bibitem{kicad}
\bibinfo{author}{{KiCad Developers}}.
\newblock \bibinfo{title}{{KiCad} {EDA}: a cross platform and open source
  electronics design automation suite, version 10}.
\newblock \bibinfo{howpublished}{\url{https://www.kicad.org}}
  (\bibinfo{year}{2026}).

\bibitem{ngspice}
\bibinfo{author}{Nenzi, P.} \& \bibinfo{author}{Vogt, H.}
\newblock \bibinfo{title}{Ngspice: open source mixed-signal circuit simulator}.
\newblock \bibinfo{howpublished}{\url{https://ngspice.sourceforge.io}}
  (\bibinfo{year}{2026}).

\bibitem{freecad}
\bibinfo{author}{{FreeCAD Developers}}.
\newblock \bibinfo{title}{{FreeCAD}: an open-source parametric {3D} modeller}.
\newblock \bibinfo{howpublished}{\url{https://www.freecad.org}}
  (\bibinfo{year}{2026}).

\bibitem{malinen2013elmer}
\bibinfo{author}{Malinen, M.} \& \bibinfo{author}{R{\aa}back, P.}
\newblock \bibinfo{title}{Elmer finite element solver for multiphysics and
  multiscale problems}.
\newblock In \bibinfo{editor}{Kondov, I.} \& \bibinfo{editor}{Sutmann, G.}
  (eds.) \emph{\bibinfo{booktitle}{Multiscale Modelling Methods for
  Applications in Materials Science}}, \bibinfo{pages}{101--113}
  (\bibinfo{publisher}{Forschungszentrum J{\"u}lich}, \bibinfo{year}{2013}).

\bibitem{liebig2013openems}
\bibinfo{author}{Liebig, T.}, \bibinfo{author}{Rennings, A.},
  \bibinfo{author}{Held, S.} \& \bibinfo{author}{Erni, D.}
\newblock \bibinfo{title}{{openEMS} -- a free and open source
  equivalent-circuit ({EC}) {FDTD} simulation platform supporting cylindrical
  coordinates suitable for the analysis of traveling wave {MRI} applications}.
\newblock \emph{\bibinfo{journal}{International Journal of Numerical Modelling:
  Electronic Networks, Devices and Fields}} \textbf{\bibinfo{volume}{26}},
  \bibinfo{pages}{680--696} (\bibinfo{year}{2013}).

\bibitem{geuzaine2009gmsh}
\bibinfo{author}{Geuzaine, C.} \& \bibinfo{author}{Remacle, J.-F.}
\newblock \bibinfo{title}{Gmsh: A {3-D} finite element mesh generator with
  built-in pre- and post-processing facilities}.
\newblock \emph{\bibinfo{journal}{International Journal for Numerical Methods
  in Engineering}} \textbf{\bibinfo{volume}{79}}, \bibinfo{pages}{1309--1331}
  (\bibinfo{year}{2009}).

\bibitem{reimers2019sbert}
\bibinfo{author}{Reimers, N.} \& \bibinfo{author}{Gurevych, I.}
\newblock \bibinfo{title}{Sentence-{BERT}: Sentence embeddings using {Siamese}
  {BERT}-networks}.
\newblock In \emph{\bibinfo{booktitle}{Proceedings of the 2019 Conference on
  Empirical Methods in Natural Language Processing}},
  \bibinfo{pages}{3982--3992} (\bibinfo{year}{2019}).

\bibitem{hammerstad1980microstrip}
\bibinfo{author}{Hammerstad, E.} \& \bibinfo{author}{Jensen, O.}
\newblock \bibinfo{title}{Accurate models for microstrip computer-aided
  design}.
\newblock In \emph{\bibinfo{booktitle}{IEEE MTT-S International Microwave
  Symposium Digest}}, \bibinfo{pages}{407--409} (\bibinfo{year}{1980}).

\bibitem{wilcoxon1945}
\bibinfo{author}{Wilcoxon, F.}
\newblock \bibinfo{title}{Individual comparisons by ranking methods}.
\newblock \emph{\bibinfo{journal}{Biometrics Bulletin}}
  \textbf{\bibinfo{volume}{1}}, \bibinfo{pages}{80--83} (\bibinfo{year}{1945}).

\bibitem{benjamini1995fdr}
\bibinfo{author}{Benjamini, Y.} \& \bibinfo{author}{Hochberg, Y.}
\newblock \bibinfo{title}{Controlling the false discovery rate: A practical and
  powerful approach to multiple testing}.
\newblock \emph{\bibinfo{journal}{Journal of the Royal Statistical Society:
  Series B (Methodological)}} \textbf{\bibinfo{volume}{57}},
  \bibinfo{pages}{289--300} (\bibinfo{year}{1995}).

\end{thebibliography}

\section*{Funding}
This work received no external funding.

\section*{Author contributions}
A.B. and K.M. conceived the idea. A.B. built Pallas14, designed and ran the experiments, analysed
the results and wrote the draft of the paper. K.M. contributed further ideas that shaped the work.
Both authors reviewed the manuscript.

\section*{Competing interests}
A.B. and K.M. are employed by Blue Origin as AI engineers. This work was done independently of
that employment, and Blue Origin did not fund, direct or review it. The authors have no financial
interest in Pallas14, which is free and open source, and declare no other competing interests.

\end{document}